\documentclass[twocolumn,english,aps,superscriptaddress]{revtex4-2}
\usepackage[T1]{fontenc}
\usepackage[utf8]{inputenc}
\usepackage{amsmath}
\usepackage{graphicx}

\makeatletter
\usepackage{amsthm}
\usepackage{amsfonts}
\usepackage{bbm}
\usepackage{epsfig}
\usepackage{babel}
\usepackage{color}
\usepackage{framed}
\usepackage{changes}
\usepackage{float}
\usepackage{array}
\usepackage{hyperref}
\hypersetup{colorlinks=true,citecolor=red,linkcolor=blue}
\usepackage[utf8]{inputenc}

\usepackage{xcolor}
\usepackage{indentfirst}

\makeatletter
\renewcommand{\subsubsection}{\@startsection{subsubsection}{3}{\z@}%
  {-3.25ex\@plus -1ex \@minus -.2ex}%
  {1.5ex \@plus .2ex}%
  {\normalfont\normalsize\itshape\bfseries\color{black}\centering}}
\makeatother

\makeatother

\usepackage{babel}
\begin{document}
\title{Triggering Nonlinear Critical Relaxation in Scalarized Black Holes}
\author{Lang Zhao}
\email{zhaolang@mail.bnu.edu.cn}

\affiliation{\textit{School of Physics and Astronomy, Beijing Normal University,
Beijing 100875, China}}
\author{Yuan-Yuan Wu}
\affiliation{\textit{Physics Department, College of Physics and Optoelectronic
Engineering, Jinan University, Guangzhou 510632, China}}
\author{Peng-Cheng Li}
\affiliation{\textit{School of Physics and Optoelectronics, South China University
of Technology, Guangzhou 510641, China}}
\author{Cheng-Yong Zhang}
\email{Corresponding author: zhangcy@nankai.edu.cn}

\affiliation{\textit{School of Physics, Nankai University, Tianjin 300071, China}}
\begin{abstract}
Scalarized black holes can exhibit prolonged nonlinear relaxation
when a perturbation drives them beyond a saddle-node bifurcation.
We investigate how this critical behavior is triggered and which features
of the subsequent evolution are determined by the dynamics near the
bifurcation. In Einstein-Maxwell-scalar theory, we perturb an additional
minimally coupled scalar field that interacts with the scalar hair
only through gravity and leaves the equilibrium branches unchanged.
Fully nonlinear evolutions show that the outgoing radiation in the
perturbing field is concentrated at early times, while the main burst
in the field supporting the hair occurs progressively later as the
threshold is approached. The bottleneck lifetime scales approximately
as $t_{b}\propto\epsilon^{-1/4}$, where $\epsilon$ is the relative
excess pulse amplitude. Similar scaling is observed for different
initial states, coupling parameters, and pulse profiles. Under a matching
assumption, an asymptotic reduction near the critical zero mode yields
an inertial saddle-node equation. The rescaled horizon trajectories
support the predicted time and amplitude scalings during the slow
stage. We further distinguish this nonlinear bottleneck from Type
I critical behavior on the unstable branch of the same equilibrium
diagram, where exponential departure from an unstable black hole gives
rise to a logarithmic lifetime. 
\end{abstract}
\maketitle

\section{Introduction}

Critical phenomena in gravitational collapse illustrate how the dynamics
near a threshold depend on the critical solution. Type I collapse
exhibits a finite mass gap and a logarithmic lifetime, $\tau\simeq-\gamma\ln|p-p_{*}|+C$,
associated with a single growing mode \citep{choptuik1996critical,brady1997phases}.
In Type II collapse, a scale-invariant critical solution gives rise
to black hole mass scaling, $M_{{\rm BH}}\propto(p-p_{*})^{\delta_{{\rm II}}}$
\citep{choptuik1993universality,gundlach2007critical,gundlach2025criticalphenomenagravitationalcollapse}.
Type I behavior also occurs in dynamical black hole scalarization,
where a trajectory can remain near an unstable scalarized black hole
before departing along its growing mode \citep{zhang2022critical,Jiang2024}.
A prolonged intermediate stage can also occur in the absence of a
nearby unstable equilibrium. 

One mechanism for such behavior is slow passage through a saddle-node
bifurcation. A stable and an unstable equilibrium merge and disappear
as a control parameter crosses a critical value \citep{izhikevich2006dynamical,strogatz2024nonlinear}.
The flow can remain slow near the former equilibria, a region known
as the saddle-node ghost \citep{kuehn2009scaling}. Black holes with
scalar hair supported by nonminimal couplings provide a setting in
which both mechanisms can be studied \citep{herdeiro2015asymptotically,doneva2024spontaneous}.
In Einstein-Maxwell-scalar (EMS) theory, the coupling function controls
the structure and dynamics of the scalarized branches \citep{PhysRevLett.121.101102,Fernandes_2019,blazquez2020einstein,niu2022dynamical}.
For example, a dilatonic coupling with $f^{\prime}(0)\neq0$ excludes
the bald Reissner-Nordström (RN) solution for electrically charged
black holes \citep{zhang2022dynamical,zhang2026evolution}. We consider
the quartic exponential coupling $f(\phi)=e^{\lambda\phi^{4}}$, with
$\lambda>0$, which satisfies $f^{\prime}(0)=0$ and admits the RN
solution. For this coupling, the stable and unstable hairy branches
merge at a critical mass $M_{*}$, while the bald RN branch extends
beyond this mass \citep{Jiang2024,zhang2026black}. The same equilibrium
diagram therefore allows two distinct forms of critical slowing down.
An evolution may approach an unstable scalarized black hole or pass
slowly through the ghost region beyond the bifurcation. Both processes
can produce a prolonged plateau in the horizon scalar field. 

Reference \citep{zhang2026black} identified a long-lived nonlinear
bottleneck beyond this merger and reported a lifetime scaling $t_{b}\sim\epsilon^{-1/4}$,
where $\epsilon=(p-p_{*})/p_{*}$ measures the relative excess of
the pulse amplitude above threshold. The scaling was observed both
for direct perturbations of the field supporting the hair and for
mass injection through a second scalar field. Related bottleneck dynamics
have also been investigated in Q-hairy black holes \citep{wu2026}.
These results raise two related questions. Which properties of the
nonlinear bottleneck depend on the perturbation that triggers the
transition, and which are determined by the dynamics near the bifurcation?
How can this slow passage be distinguished from Type I critical behavior
associated with the unstable branch of the same equilibrium diagram? 

The two-field EMS model of Ref. \citep{zhang2026black} allows us
to address these questions. The original scalar field $\phi$ supports
the hair, while an additional minimally coupled field $\psi$ interacts
with $\phi$ only through the geometry. A similar strategy was used
by Hawley and Choptuik to study Type I critical collapse by perturbing
a boson star with a massless scalar field \citep{hawley2000boson}.
Regularity at the horizon and the condition $\psi\rightarrow0$ at
infinity imply that $\psi$ vanishes on the static backgrounds. The
equilibrium branches are therefore unchanged. By perturbing $\psi$
alone, we can follow the radiation from the triggering field and the
response of the scalar hair separately. 

Building on the results of Ref. \citep{zhang2026black}, we examine
how the triggering pulse affects the subsequent nonlinear relaxation.
The outgoing flux in $\psi$ is concentrated at early times, while
the dominant burst in $\phi$ shifts to later times as the threshold
is approached. To understand this separation, we study how the mass
perturbation enters the dynamics of the critical zero mode \citep{keener2019principles,kuznetsov1998elements}.
The resulting effective equation predicts both the time scale and
the amplitude of the slow evolution, which we test using rescaled
horizon trajectories. We also compare the bottleneck with Type I critical
evolution near unstable scalarized black holes \citep{zhang2022critical,Jiang2024},
focusing on the origin of the intermediate plateau and the associated
lifetime scaling. 

This paper is organized as follows. Section II introduces the model,
the static solutions, and the numerical methods. Section III presents
the nonlinear evolution and the outgoing energy flux. In Section IV,
we examine the scaling of the bottleneck, develop an effective description
of the slow dynamics, and compare our results with Type I critical
behavior. Section V summarizes our findings and discusses open questions. 

\section{Model, Static Solutions, and Numerical Methods }

\subsection{Two-Field EMS Model and Equations of Motion}

We consider the EMS theory supplemented by an additional real scalar
field $\psi$. The original scalar field $\phi$ is nonminimally coupled
to the Maxwell field through the coupling function $f(\phi)$, whereas
$\psi$ is minimally coupled to gravity and has no direct coupling
to the electromagnetic field. The two scalar fields therefore interact
indirectly through the spacetime geometry. The action is 
\begin{gather}
S=\frac{1}{16\pi}\int d^{4}x\sqrt{-g}[R-2\nabla_{\mu}\phi\nabla^{\mu}\phi-2\nabla_{\mu}\psi\nabla^{\mu}\psi\nonumber \\
-f(\phi)F_{\mu\nu}F^{\mu\nu}],
\end{gather}
where $R$ is the Ricci scalar, $A_{\mu}$ is the electromagnetic
potential, and $F_{\mu\nu}=\partial_{\mu}A_{\nu}-\partial_{\nu}A_{\mu}$
is the Maxwell field strength. The coupling function is $f(\phi)=e^{\lambda\phi^{4}}$,
where $\lambda>0$ is dimensionless. It satisfies $f(\phi)\geq1$
and is invariant under $\phi\rightarrow-\phi$. 

Varying the action yields the Einstein equations 
\begin{equation}
R_{\mu\nu}-\frac{1}{2}g_{\mu\nu}R=2(T^{\phi}_{\mu\nu}+T^{\psi}_{\mu\nu}+f(\phi)T^{A}_{\mu\nu}),
\end{equation}
where $R_{\mu\nu}$ is the Ricci tensor, and the energy-momentum tensors
for the scalar fields $\phi,\psi$ and the Maxwell field $A_{\mu}$
are expressed as
\begin{equation}
T^{\phi}_{\mu\nu}=\partial_{\mu}\phi\partial_{\nu}\phi-\frac{1}{2}g_{\mu\nu}\nabla_{\rho}\phi\nabla^{\rho}\phi,
\end{equation}
\begin{equation}
T^{\psi}_{\mu\nu}=\partial_{\mu}\psi\partial_{\nu}\psi-\frac{1}{2}g_{\mu\nu}\nabla_{\rho}\psi\nabla^{\rho}\psi,
\end{equation}
\begin{equation}
T^{A}_{\mu\nu}=F_{\mu\rho}F^{\hspace*{0.3em}\rho}_{\nu}-\frac{1}{4}g_{\mu\nu}F_{\rho\sigma}F^{\rho\sigma}.
\end{equation}
The scalar field equations are 
\begin{equation}
\nabla_{\mu}\nabla^{\mu}\phi-\frac{1}{4}\frac{df(\phi)}{d\phi}F_{\mu\nu}F^{\mu\nu}=0,
\end{equation}
\begin{equation}
\nabla_{\mu}\nabla^{\mu}\psi=0.
\end{equation}
The $\psi$ field obeys a homogeneous Klein-Gordon equation and has
no direct coupling to the Maxwell field. Its influence on the EMS
sector is mediated by the spacetime geometry through its energy-momentum
tensor. The Maxwell equations take the form 
\begin{equation}
\nabla_{\mu}(f(\phi)F^{\mu\nu})=0.\label{eq:Meq}
\end{equation}
To study the fully nonlinear evolution of spherically symmetric black
holes, we adopt Painlevé--Gullstrand (PG) coordinates, in which the
metric takes the form 
\begin{equation}
ds^{2}=-(1-\zeta^{2})\alpha^{2}dt^{2}+2\alpha\zeta dtdr+dr^{2}+r^{2}d\Omega^{2},
\end{equation}
where $d\Omega^{2}=d\theta^{2}+\sin^{2}\theta d\varphi^{2}$, and
$\alpha,\zeta$ are functions of $t$ and $r$. The future-directed
unit normal vector to the constant-$t$ hypersurfaces is $n^{\mu}=(\alpha^{-1},-\zeta,0,0)$.
The PG coordinates are regular at the apparent horizon, defined by
$\zeta(t,r_{h})=1$. They allow the computational domain to extend
inside the horizon \citep{liu2023critical,Ziprick_2009,zhang2024nonlinear,zhang2022critical,Xiong2022,zhang2022dynamical,Liu2023,Jiang2024,Zhang2025,Zhao2025,Ye2026,Xu2026}.
For Reissner-Nordström (RN) black hole solutions, $\alpha=1,\zeta(r)=\sqrt{\frac{2M}{r}-\frac{Q^{2}}{r^{2}}}$. 

We choose the gauge $A_{\mu}dx^{\mu}=A(t,r)dt$. Equation (\ref{eq:Meq})
then gives 
\begin{equation}
\partial_{r}(r^{2}f(\phi)\frac{1}{\alpha}\partial_{r}A)=0,\ \partial_{t}(r^{2}f(\phi)\frac{1}{\alpha}\partial_{r}A)=0.
\end{equation}
Integrating these equations gives 
\begin{equation}
\partial_{r}A=\frac{Q\alpha}{r^{2}f(\phi)}.\label{eq:drA}
\end{equation}
Here $Q$ is the conserved electric charge. We set $Q=1$ throughout
this work. To reduce the field equations to a first-order evolution
system, we introduce auxiliary variables 
\begin{equation}
\Pi=n^{\mu}\nabla_{\mu}\phi=\frac{1}{\alpha}\partial_{t}\phi-\zeta\partial_{r}\phi,\label{eq:Pi}
\end{equation}
\begin{equation}
P=n^{\mu}\nabla_{\mu}\psi=\frac{1}{\alpha}\partial_{t}\psi-\zeta\partial_{r}\psi.\label{eq:P}
\end{equation}
The Einstein equations can be reduced to 
\begin{gather}
\partial_{r}\zeta=\frac{r}{2\zeta}\left[(\partial_{r}\phi)^{2}+(\partial_{r}\psi)^{2}+\Pi^{2}+P^{2}\right]+\frac{Q^{2}}{2r^{3}\zeta f(\phi)}\nonumber \\
+r\Pi\partial_{r}\phi+rP\partial_{r}\psi-\frac{\zeta}{2r},\label{eq:drzeta}
\end{gather}
\begin{equation}
\partial_{r}\alpha=-\frac{r\alpha(\Pi\partial_{r}\phi+P\partial_{r}\psi)}{\zeta},\label{eq:dra}
\end{equation}
\begin{gather}
\partial_{t}\zeta=\frac{r\alpha}{\zeta}[(\Pi+\zeta\partial_{r}\phi)(\Pi\zeta+\partial_{r}\phi)\nonumber \\
+(P+\zeta\partial_{r}\psi)(P\zeta+\partial_{r}\psi)].\label{eq:dtzeta}
\end{gather}
The scalar-field equations yield 
\begin{equation}
\partial_{t}\phi=\alpha(\Pi+\zeta\partial_{r}\phi),\label{eq:dtPhi}
\end{equation}
\begin{equation}
\partial_{t}\Pi=\frac{\partial_{r}\left[(\Pi\zeta+\partial_{r}\phi)\alpha r^{2}\right]}{r^{2}}+\frac{\alpha}{2}\frac{Q^{2}}{r^{4}f^{2}(\phi)}\frac{df(\phi)}{d\phi},\label{eq:dtPi}
\end{equation}
\begin{equation}
\partial_{t}\psi=\alpha(P+\zeta\partial_{r}\psi),\label{eq:dtPsi}
\end{equation}
\begin{equation}
\partial_{t}P=\frac{\partial_{r}\left[(P\zeta+\partial_{r}\psi)\alpha r^{2}\right]}{r^{2}}.\label{eq:dtP}
\end{equation}

\subsection{Static Solution Space and the Saddle-Node Bifurcation}

We first examine the static solutions that determine the location
and structure of the saddle-node bifurcation. Under static conditions
($\partial_{t}\phi=\partial_{t}\psi=\partial_{t}\alpha=\partial_{t}\zeta=0$),
the field equations in PG coordinates reduce to a set of ordinary
differential equations in the radial direction. The Klein-Gordon equation
for $\psi$ reduces to 
\begin{equation}
\partial_{r}\left[\alpha_{s}r^{2}(1-\zeta^{2}_{s})\psi^{\prime}_{s}\right]=0.\label{eq:dr}
\end{equation}
Integrating equation (\ref{eq:dr}) once gives $\alpha_{s}r^{2}(1-\zeta^{2}_{s})\psi^{\prime}_{s}=C$,
where $C$ is an integration constant. Regularity at the horizon,
where $\zeta_{s}(r_{h})=1$, requires $C=0$. It follows that $\psi^{\prime}_{s}=0$
outside the horizon. The asymptotic condition $\psi_{s}\rightarrow0$
then yields $\psi_{s}(r)\equiv0$. 

Equations (\ref{eq:dtPsi}) and (\ref{eq:dtP}) also preserve $\psi=P=0$
during the evolution. The original EMS model is thus an invariant
sector of the extended system. Both sets of evolutions considered
below share the same static black hole solutions. 

For the remaining fields $\alpha_{s},\zeta_{s}$ and $\phi_{s}$,
the static equations take the following forms. The metric function
$\alpha_{s}$ satisfies 
\begin{equation}
0=\partial_{r}\alpha_{s}-r\alpha_{s}(\partial_{r}\phi_{s})^{2}.\label{eq:s1}
\end{equation}
The metric function $\zeta_{s}$ satisfies 
\begin{equation}
0=\partial_{r}\zeta_{s}+\frac{\zeta_{s}}{2r}-\frac{r(1-\zeta^{2}_{s})}{2\zeta_{s}}(\partial_{r}\phi_{s})^{2}-\frac{Q^{2}}{2r^{3}\zeta_{s}f(\phi_{s})}.\label{eq:s2}
\end{equation}
The scalar field $\phi_{s}$ satisfies a second-order equation 
\begin{gather}
0=\partial^{2}_{r}\phi_{s}+\frac{1}{\zeta^{2}_{s}-1}[(\zeta^{2}_{s}-2+\frac{Q^{2}}{r^{2}f(\phi_{s})})\frac{\partial_{r}\phi_{s}}{r}\nonumber \\
-\frac{Q^{2}}{2r^{4}f^{2}(\phi_{s})}\frac{df(\phi_{s})}{d\phi_{s}}].\label{eq:s3}
\end{gather}
The denominator $\zeta^{2}_{s}-1$ vanishes at the horizon. Regularity
of the solution requires the numerator to vanish simultaneously. This
condition relates $\phi_{h}$ to the radial derivative of $\phi_{s}$
at the horizon and provides the horizon boundary condition used in
the shooting method. The specific value of $\phi_{h}$ is then determined
by the asymptotic condition $\phi_{s}\rightarrow0$ at spatial infinity. 

The boundary conditions for the static system are as follows. At the
horizon $r=r_{h}$, regularity demands 
\begin{equation}
\phi_{s}\rightarrow\phi_{h},\ \zeta_{s}\rightarrow1,\ \alpha_{s}\rightarrow\alpha_{h},
\end{equation}
where $\phi_{h}$ and $\alpha_{h}$ are finite constants. At spatial
infinity, asymptotic flatness requires 
\begin{equation}
\phi_{s}\rightarrow\frac{Q_{s}}{r},\ \zeta_{s}\rightarrow\sqrt{\frac{2M}{r}},\ \alpha_{s}\rightarrow1,
\end{equation}
where $M$ is the total mass and $Q_{s}$ is the scalar charge of
the $\phi$ field. These quantities are extracted from the asymptotic
behavior via $M=\underset{r\rightarrow\infty}{\lim}\frac{r}{2}\zeta^{2}_{s}$
and $Q_{s}=-\underset{r\rightarrow\infty}{\lim}r^{2}\partial_{r}\phi_{s}$.
For fixed charge $Q$ (we set $Q=1$ as our unit length scale throughout)
and fixed coupling parameter $\lambda$, the solution space is parametrized
by the horizon radius $r_{h}$ and the horizon value $\phi_{h}$.
For a given $r_{h}$, adjusting $\phi_{h}$ via a shooting method
yields a solution satisfying the boundary conditions at infinity.
These parameters satisfy a generalized Smarr relation 
\begin{equation}
M^{2}+Q^{2}_{s}=Q^{2}+\frac{r^{2}_{h}\alpha^{2}_{h}}{4}(1-\frac{Q^{2}}{r^{2}_{h}f(\phi_{h})})^{2},
\end{equation}
which provides a useful check of numerical accuracy \citep{zhang2026black}. 

\begin{figure}[h]
\begin{centering}
\includegraphics[width=0.99\linewidth]{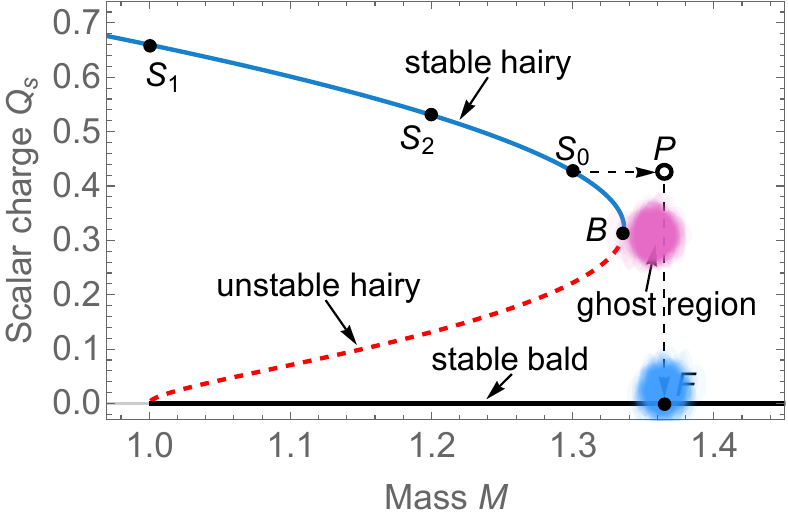}
\par\end{centering}
{\footnotesize\caption{{\footnotesize\label{fig1}Static black hole solutions in the EMS
theory for $Q=1$ and $\lambda=100$. The stable hairy branch (solid
blue) and the unstable hairy branch (dashed red) merge at the saddle-node
point $B$. The black line represents the bald RN branch with $Q_{s}=0$.
The dashed arrows show a schematic projection of the evolution from
$S_{0}$ through the nonequilibrium configuration $P$ toward the
bald solution $F$. The shaded region near $B$ indicates the ghost
region. }}
}{\footnotesize\par}
\end{figure}

Figure \ref{fig1} shows the static solutions for $\lambda=100$.
In the $Q_{s}$-$M$ plane, three branches exist: the bald RN branch
with $Q_{s}=0$ (black solid line), and two hairy branches, one linearly
stable (blue solid line) and one unstable (red dashed line). The stable
and unstable hairy branches meet and annihilate at the tipping point
$B$ ($M=M_{*},Q_{s}=Q_{s*}$), forming a saddle-node bifurcation. 

The stability classification follows from the radial perturbation
analyses of the corresponding hairy branches \citep{Jiang2024,blazquez2021quasinormal}.
At the bifurcation point, the linearized static equations admit a
zero mode associated with the merger of the two hairy branches. This
mode provides the relevant degree of freedom for the slow dynamics
near the bifurcation. As shown in Sec.IV.A, the same branch structure
persists for the coupling parameters considered here, although the
critical mass and the extent of the hairy branches vary with $\lambda$. 

The dashed arrows in Fig. \ref{fig1} illustrate the evolution associated
with the nonlinear bottleneck. Starting from the stable hairy black
hole $S_{0}$ with $M=1.3<M_{*}\simeq1.33652$, we perturb only $\psi$.
A sufficiently strong pulse drives the system beyond the fold toward
the nonequilibrium configuration $P$. The evolution can remain in
the ghost region for a time much longer than the duration of the incident
pulse before the black hole loses its hair and settles on the RN branch.
The unstable hairy branch in the same diagram also admits Type I critical
evolution. We examine this second possibility in Sec.IV.C, where the
corresponding trajectories are illustrated in Fig. \ref{fig11}. 

\subsection{Dynamical Evolution}

We adopt the same fully nonlinear numerical relativity framework as
in Ref. \citep{zhang2026black}, evolving the system with two scalar
fields in PG coordinates. To map the infinite radial domain onto a
finite computational grid, we introduce the compactified coordinate
$z=r/(r+k)$, where $k$ is a constant. Throughout this work, we set
$k=20$. The computational domain extends from $z_{c}=r_{c}/(r_{c}+k)$
to $z=1$ (spatial infinity). Because PG coordinates are horizon-penetrating,
the computational domain can be extended inside the apparent horizon.
The inner boundary $r_{c}$ is placed slightly inside the initial
apparent horizon and remains inside it throughout the evolution. No
boundary data are required there for the evolution equations. 

We discretize the $z$-coordinate uniformly with a typical resolution
of $2^{12}$ grid points. Spatial derivatives are approximated by
fourth-order finite differences, and time integration is performed
via a fourth-order Runge-Kutta method. Kreiss-Oliger dissipation is
added to suppress high-frequency numerical noise \citep{kreiss1973methods}.
To assess numerical convergence, we denote by $u_{N}$ the numerical
solution obtained with $N$ grid points and estimate the convergence
factor as 
\begin{equation}
\frac{u_{2N}-u_{N}}{u_{4N}-u_{2N}}=2^{n}+\mathcal{O}(1/N),
\end{equation}
where $n$ is the order of accuracy. The measured convergence factors
are consistent with fourth-order convergence. 

\vspace{1.25ex}\noindent{\normalsize\itshape\bfseries\color{black} Initial data}

\vspace{0.5ex}\noindent{}We construct the initial data by superimposing
an ingoing localized pulse on the $\psi$ field, while keeping the
$\phi$ field at its static background configuration. Specifically,
we first obtain a static hairy black hole solution ($\alpha_{s}(r),\zeta_{s}(r),\phi_{s}(r),\psi_{s}(r)=0$)
for chosen parameters ($Q,\lambda,r_{h}$) using the shooting method,
and compute the corresponding background canonical momenta $\Pi_{s}(r)=-\zeta_{s}(r)\partial_{r}\phi_{s}(r)$
and $P_{s}(r)=0$. The initial matter-field data are given by 
\begin{equation}
\phi_{in}(r)=\phi_{s}(r),
\end{equation}
\begin{equation}
\psi_{in}(r)=\psi_{s}(r)+\delta\psi(r)=\delta\psi(r),
\end{equation}
\begin{equation}
\Pi_{in}(r)=\Pi_{s}(r),
\end{equation}
\begin{equation}
P_{in}(r)=P_{s}(r)+\partial_{r}\delta\psi(r)=\partial_{r}\delta\psi(r).\label{eq:32}
\end{equation}
The choice $P_{in}(r)=\partial_{r}\delta\psi(r)$ produces a predominantly
ingoing pulse and reduces spurious outgoing radiation in the initial
data. 

We consider two pulse profiles. The Gaussian pulse is given by 
\begin{equation}
\delta\psi(r)=-pe^{-\frac{(r-r_{0})^{2}}{\sigma^{2}}}.\label{eq:33}
\end{equation}
Here $r_{0}$ and $\sigma$ specify the center and width of the pulse.
We also consider a pulse with compact support, 
\begin{equation}
\delta\psi(r)=p(\frac{r}{r-r_{1}})^{5}(\frac{r}{r_{2}-r})^{5}e^{-\frac{r}{r-r_{1}}-\frac{r}{r_{2}-r}},\ r_{1}<r<r_{2}.\label{eq:34}
\end{equation}
The pulse vanishes outside $r_{1}<r<r_{2}$. Comparing these profiles
allows us to examine the sensitivity of the bottleneck to the shape
of the initial perturbation. 

The pulse amplitude $p$ serves as the control parameter. For each
family of initial data, we locate the threshold $p_{*}$ by bisection
between evolutions that retain scalar hair and those that settle to
a bald black hole. We characterize the distance from this threshold
by $\epsilon=(p-p_{*})/p_{*}$, $\varepsilon_{{\rm num}}=(M_{p}-M_{p_{*}})/M_{p_{*}}$,
where $\ensuremath{M_{p}}$ is the total initial mass for a pulse
of amplitude $p$, and $M_{p_{*}}$ is its value at the dynamical
threshold. The first quantity measures the change in the applied perturbation,
while the second measures the corresponding change in the initial
mass. In Figs. \ref{fig4} and \ref{fig10}$(b)$, we abbreviate $\varepsilon_{{\rm num}}$
as $\varepsilon$. 

\vspace{1.25ex}\noindent{\normalsize\itshape\bfseries\color{black} Evolution and diagnostics}

\vspace{0.5ex}\noindent{}Given the initial matter-field variables
$\phi_{in},\psi_{in},\Pi_{in}$ and $P_{in}$, we solve the radial
Einstein equations (\ref{eq:drzeta}) and (\ref{eq:dra}) to obtain
the initial metric functions $\zeta$ and $\alpha.$ During the evolution,
we advance $\zeta,\phi,\Pi,\psi$ and $P$ using equations (\ref{eq:dtzeta}-\ref{eq:dtP})
and solve equation (\ref{eq:dra}) for $\alpha$ on each time slice.
Equation (\ref{eq:drzeta}) is used only in constructing the initial
data. 

At spatial infinity, we impose the boundary conditions $\phi\rightarrow0,\psi\rightarrow0,\Pi\rightarrow0$,
and $P\rightarrow0$. For the metric function $\zeta$, we impose
$\ensuremath{s\equiv\lim_{r\to\infty}\sqrt{r}\zeta=\sqrt{2M}}$, where
$M$ is the total mass of the system. The normalization $\ensuremath{\alpha\to1}$
at spatial infinity fixes the asymptotic time coordinate. During the
evolution, the apparent horizon is located by the condition $\zeta(t,r_{h})=1$,
and the horizon value of the scalar field $\phi_{h}(t)$ is obtained
by interpolation. 

In a dynamical, spherically symmetric spacetime, the Misner--Sharp
mass \citep{misner1964relativistic,hayward1996gravitational} measures
the energy contained within a sphere of areal radius $r$. It is defined
by 
\begin{equation}
m(t,r)=\frac{r}{2}(1-g^{\mu\nu}\nabla_{\mu}r\nabla_{\nu}r).
\end{equation}
In PG coordinates, this expression reduces to $m(t,r)=\frac{r}{2}\zeta(t,r)^{2}$.
In asymptotically flat spacetimes, this quantity approaches the total
mass at spatial infinity and the Bondi--Sachs mass at future null
infinity. Differentiating with respect to time gives the outgoing
energy flux, 
\begin{gather}
-\frac{dm(t,r)}{dt}=-r^{2}\alpha[(\Pi+\zeta\partial_{r}\phi)(\Pi\zeta+\partial_{r}\phi)\nonumber \\
+(P+\zeta\partial_{r}\psi)(P\zeta+\partial_{r}\psi)].\label{eq:dnf}
\end{gather}
We write the two contributions in equation (\ref{eq:dnf}) as $\mathcal{F}_{\phi}$
and $\mathcal{F}_{\psi}$, respectively, including the common factor
$-r^{2}\alpha$ in each. Both are evaluated on the same evolving geometry.
Their sum gives the net outward flux at fixed radius. 

\section{Critical Dynamics Across the Saddle-Node Bifurcation}

\subsection{Nonlinear Relaxation and Critical Slowing Down}

\begin{figure}[h]
\begin{centering}
\includegraphics[width=0.99\linewidth]{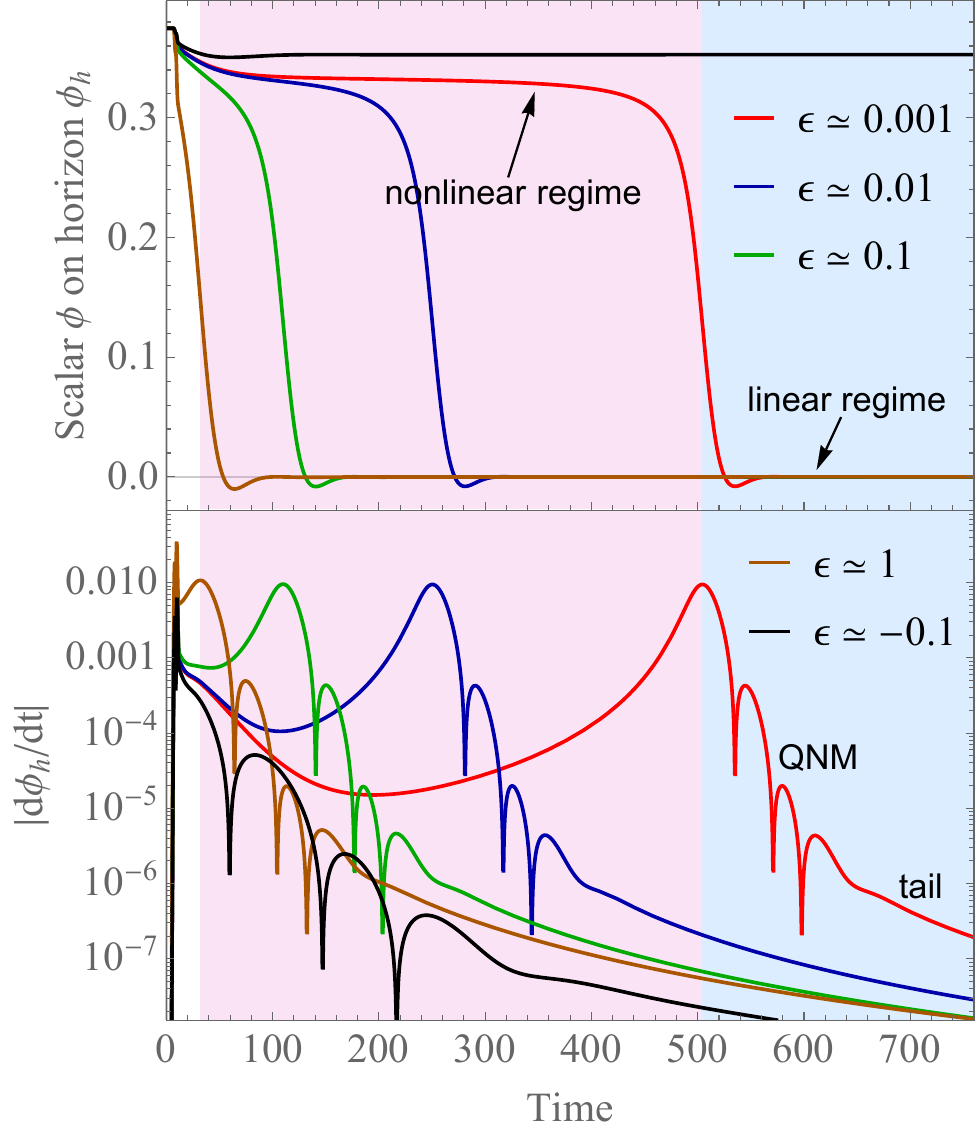}
\par\end{centering}
{\footnotesize\caption{{\footnotesize\label{fig2}Horizon dynamics across the saddle-node
bifurcation. Top: evolution of the horizon scalar field} $\phi_{h}(t)$.
{\footnotesize Bottom: its time derivative} $|d\phi_{h}/dt|${\footnotesize ,
which reveals the different relaxation stages. }All simulations start
from the stable hairy solution $S_{0}${\footnotesize{} (}$M=1.3${\footnotesize )
}shown in Fig. \ref{fig1}{\footnotesize , and are driven by an ingoing
Gaussian} $\psi${\footnotesize -field pulse }$\delta\psi=-pe^{-(r-16)^{2}/4}${\footnotesize ,
with threshold }$p_{*}=0.012748${\footnotesize . For supercritical
perturbations (red: }$\epsilon\simeq0.001${\footnotesize , blue: }$\epsilon\simeq0.01${\footnotesize ,
}green: $\epsilon\simeq0.1${\footnotesize , }brown: $\epsilon\simeq1${\footnotesize ),
the system first enters a nonlinear relaxation phase before the linear
ringdown, and the duration of this phase decreases with increasing
}$\epsilon${\footnotesize . The subcritical case ( }$\epsilon\simeq-0.1${\footnotesize ,
black curve) instead relaxes promptly through standard QNM decay.
The post-plateau maximum of} $|d\phi_{h}/dt|$ {\footnotesize marks
the end of the nonlinear relaxation stage. }}
}{\footnotesize\par}
\end{figure}

We perturb $S_{0}$ ($M_{0}=1.3,Q=1,\lambda=100$) with an ingoing
Gaussian pulse in $\psi$. Figure \ref{fig2} tracks the response
of the hair through the horizon value $\phi_{h}(t)$. Below threshold
($\epsilon\simeq-0.1$), $\phi_{h}$ relaxes to a nonzero value on
the stable hairy branch. Above threshold, the final black hole is
bald. 

The approach to the bald state becomes markedly slower near threshold.
For $\epsilon\simeq0.001$, the initial transient subsides around
$t\simeq20$, yet $\phi_{h}$ remains nearly constant for about $500$
time units. During this plateau, $|d\phi_{h}/dt|$ departs from the
exponential envelope characteristic of the subsequent quasinormal-mode
(QNM) ringdown \citep{blazquez2021quasinormal,berti2009quasinormal,konoplya2011quasinormal,berti2026black},
which is followed by a late-time tail \citep{gundlach1994late,gundlach1994}.
We denote by $t_{{\rm peak}}$ the time at which $|d\phi_{h}/dt|$
reaches its maximum after the plateau. This peak marks the transition
from slow evolution to rapid loss of scalar hair. Among the near-threshold
evolutions, the peak heights are similar even as the peak times separate.
The strongest dependence on the pulse amplitude thus appears in the
waiting time preceding the rapid loss of hair. Although a similar
plateau occurs in Type I critical evolution, the plateau in Fig. \ref{fig2}
arises from slow passage through the ghost region beyond the fold.
We discuss this distinction in Sec.IV.C. 

\subsection{Power-Law Scaling }

\begin{figure}[h]
\begin{centering}
\includegraphics[width=0.96\linewidth]{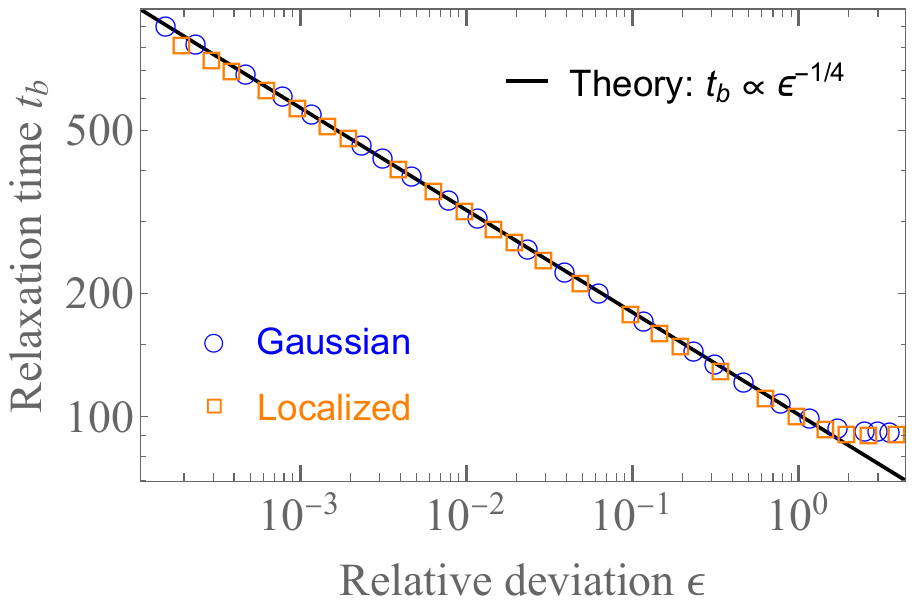}
\par\end{centering}
{\footnotesize\caption{{\footnotesize\label{fig3}}Bottleneck time $t_{b}$ as a function
of the relative pulse amplitude deviation $\epsilon=(p-p_{*})/p_{*}$.
Blue circles and orange squares represent the Gaussian and compact
pulses in equations (\ref{eq:33}) and (\ref{eq:34}), respectively.
The Gaussian pulse has $r_{0}=16$ and $\sigma=2$, while the compact
pulse has $r_{1}=7$ and $r_{2}=8$. The black line shows the predicted
scaling $t_{b}\propto\epsilon^{-1/4}$. A subset of the Gaussian pulse
data also appears in Fig. \ref{fig3} of Ref. \citep{zhang2026black}. }
}{\footnotesize\par}
\end{figure}

The Gaussian and compact pulses in equations (\ref{eq:33}) and (\ref{eq:34})
give different thresholds, $p_{*}=0.012748$ and $p_{*}=0.102313$,
respectively. For the scaling analysis, we use $t_{b}=t_{{\rm peak}}+t_{0}$,
where $t_{0}$ is held fixed as the pulse amplitude varies within
each data set. A finite time offset does not affect the leading asymptotic
exponent. Figure \ref{fig3} shows that both pulse profiles approximately
follow 
\begin{equation}
t_{b}\propto\epsilon^{-1/4}.\label{eq:37}
\end{equation}

\begin{figure}[h]
\begin{centering}
\includegraphics[width=0.96\linewidth]{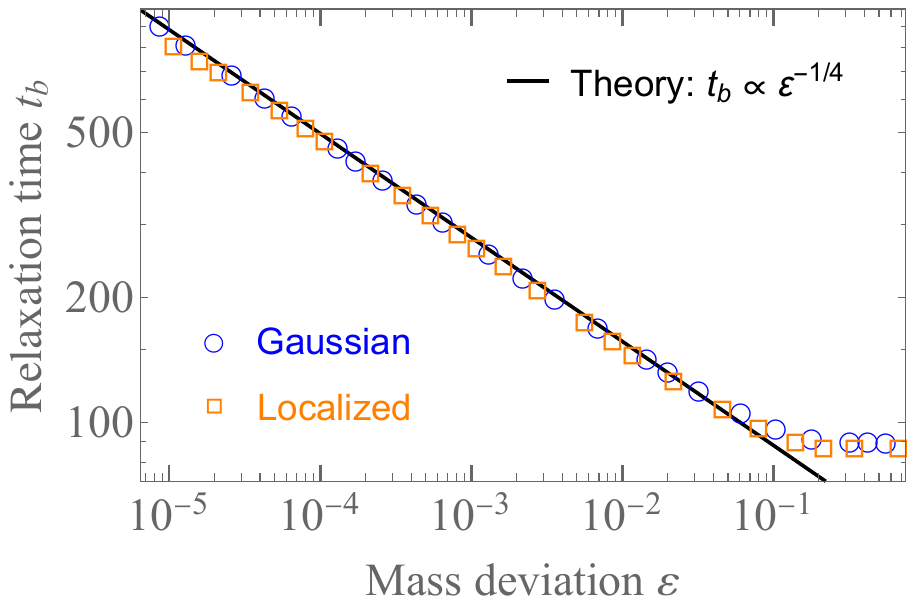}
\par\end{centering}
{\footnotesize\caption{{\footnotesize\label{fig4}}Bottleneck time for the evolutions in
Fig. \ref{fig3} plotted against the initial mass deviation $\varepsilon=(M_{p}-M_{p_{*}})/M_{p_{*}}$.
The black line shows the reference scaling $t_{b}\propto\varepsilon^{-1/4}$.
The symbols are the same as in Fig. \ref{fig3}. }
}{\footnotesize\par}
\end{figure}

Deviations become more apparent for large pulses, where the plateau
is short. Figure \ref{fig4} shows the bottleneck scaling in terms
of the initial mass deviation $\varepsilon_{{\rm num}}$. For a smooth
family with $(dM_{p}/dp)_{p=p_{*}}\neq0$, a Taylor expansion gives
\begin{equation}
\varepsilon_{{\rm num}}=\frac{p_{*}}{M_{p_{*}}}\left.\frac{dM_{p}}{dp}\right|_{p_{*}}\epsilon+O(\epsilon^{2}).
\end{equation}
The leading exponent is unchanged under this smooth change of parameter,
although the proportionality coefficient can depend on the initial
data. This explains why the two parametrizations in Figs. \ref{fig3}
and \ref{fig4} give similar scaling behavior. 

The lifetime scaling alone does not identify which field carries the
delayed radiation. We address this question by examining the outgoing
energy flux. 

\subsection{Separating the Trigger from the Delayed Emission}

\begin{figure}[h]
\begin{centering}
\includegraphics[width=0.96\linewidth]{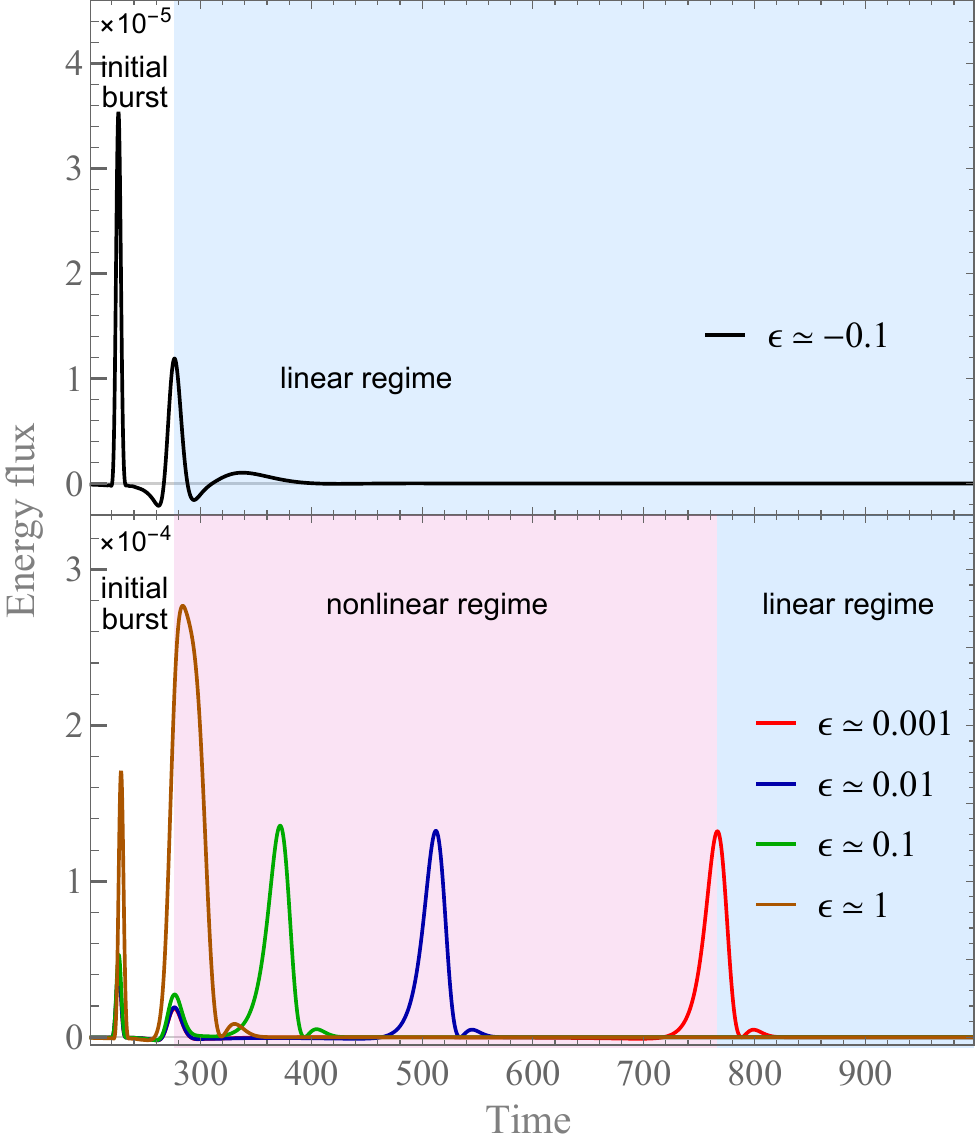}
\par\end{centering}
{\footnotesize\caption{{\footnotesize\label{fig5}Outgoing energy flux at} $r=200${\footnotesize{}
for Gaussian pulses. The upper and lower panels show subcritical and
supercritical evolutions, respectively. Near the threshold, the supercritical
signal consists of a prompt burst, an interval of weak emission, and
a delayed burst followed by QNM ringdown. The interval of weak emission
shortens as} $\epsilon${\footnotesize{} increases and is barely visible
for} $\epsilon\simeq1${\footnotesize . The subcritical evolution shows
no comparable delayed burst. }}
}{\footnotesize\par}
\end{figure}

We measure the outward flux $-dm/dt$ at $r=200$ for the Gaussian
pulses of Fig. \ref{fig2}. The radiation reaches this sphere after
a propagation delay, so we compare intervals between features of the
signal rather than equating the burst time at $r=200$ with the peak
time at the horizon. In Fig. \ref{fig5} the subcritical pulse produces
a prompt signal followed by decay. Just above threshold, an interval
of weak emission separates the prompt signal from a second, sharp
burst. This interval lengthens as $\epsilon$ decreases and is barely
resolved for $\epsilon\simeq1$. 

\begin{figure}[h]
\begin{centering}
\includegraphics[width=0.96\linewidth]{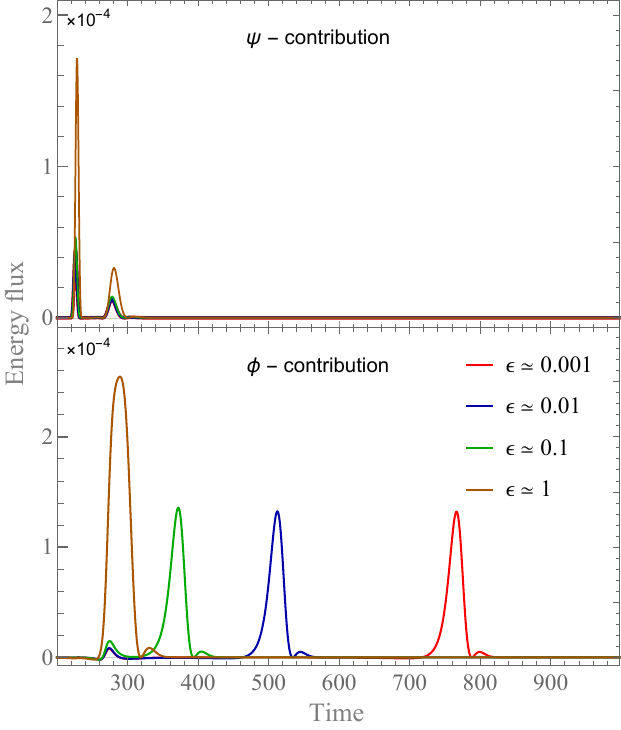}
\par\end{centering}
{\footnotesize\caption{{\footnotesize\label{fig6}Contributions of} $\psi${\footnotesize{}
(upper panel) and} $\phi${\footnotesize{} (lower panel) to the outgoing
energy flux at} $r=200${\footnotesize{} for the supercritical evolutions
in }Fig. \ref{fig5}{\footnotesize . The two contributions are defined
in }equation (\ref{eq:dnf}){\footnotesize . As }$\epsilon${\footnotesize{}
decreases, the main peak in }$\mathcal{F}_{\phi}${\footnotesize{} shifts
to later times, while} $\mathcal{F}_{\psi}${\footnotesize{} remains
concentrated at early times. }}
}{\footnotesize\par}
\end{figure}

Figure \ref{fig6} separates the outgoing flux into its two scalar
contributions. The $\psi$ signal remains concentrated at early times.
No comparable late peak develops in $\mathcal{F}_{\psi}$ as the threshold
is approached. The dominant peak in $\mathcal{F}_{\phi}$, by contrast,
shifts progressively later. For $\epsilon\simeq0.1,0.01$, and $0.001$,
its height changes little compared with the shift in its arrival time.
The long delay and the short duration of the burst are thus distinct
features of the response. 

Delayed signals can also arise from wave scattering in a double-peaked
effective potential around a hairy black hole \citep{guo2022echoes}.
In our case, the pulse in $\psi$ changes the geometry on which the
scalar hair evolves. Once the system has passed beyond the fold, the
horizon field can remain close to its value at the bifurcation even
after the prompt radiation in $\psi$ has subsided. During this stage,
the outward flux is weak. As the evolution leaves the ghost region,
the rapid change in the scalar hair produces the delayed burst in
$\phi$. 

The separation of the two signals in Fig. \ref{fig6} suggests that
the triggering pulse controls access to the bottleneck, while the
subsequent delay is associated with the slow evolution of the scalar
hair. In Sec.IV.B, we examine how the mass perturbation produced by
the pulse enters the effective dynamics of the critical mode. 

\section{CRITICAL SCALING AND EFFECTIVE DYNAMICS}

\subsection{Dependence on the Initial State and Coupling}

\begin{figure}[h]
\begin{centering}
\includegraphics[width=0.96\linewidth]{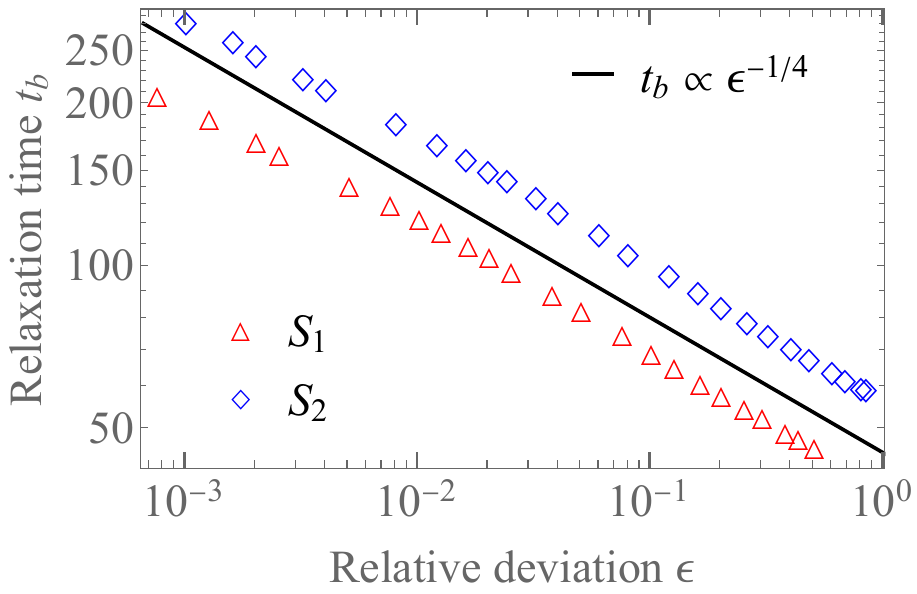}
\par\end{centering}
{\footnotesize\caption{{\footnotesize\label{fig7}Relaxation time for }$S_{1}$ ($M=1.0$,
red triangles) and $S_{2}$ ($M=1.2$, blue diamonds) at $\lambda=100$.
Each series uses its own threshold. The $S_{1}$ data and a subset
of the $S_{2}$ data also appear in Fig.3 of Ref. \citep{zhang2026black}. }
}{\footnotesize\par}
\end{figure}

For all evolutions in Figs. \ref{fig7} and \ref{fig9}, we perturb
$\psi$ with the Gaussian pulse in equation (\ref{eq:33}), using
$r_{0}=16$ and $\sigma=2$. At fixed $\lambda=100$, Fig. \ref{fig7}
compares evolutions starting from $S_{1}$ ($M=1.0$) and $S_{2}$
($M=1.2$). Both families exhibit similar scaling with respect to
their own thresholds. Over the range shown, the bottleneck time is
longer for $S_{2}$ at the same relative amplitude deviation. 

\begin{figure}[h]
\begin{centering}
\includegraphics[width=0.96\linewidth]{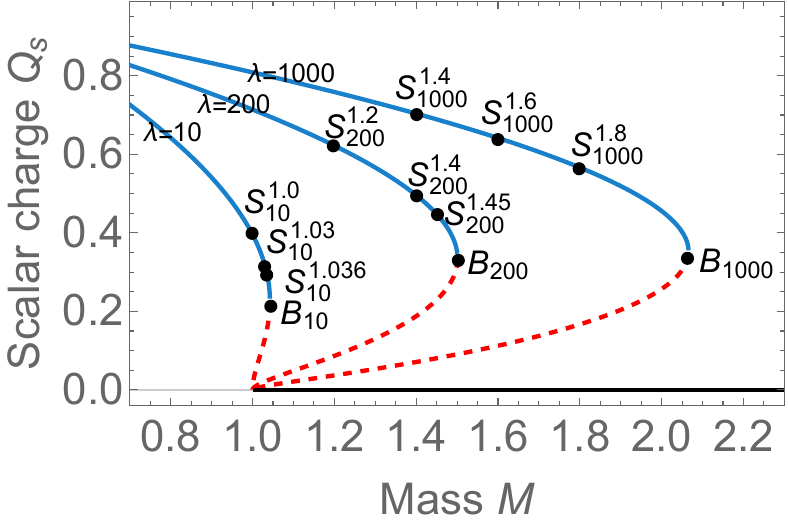}
\par\end{centering}
{\footnotesize\caption{{\footnotesize\label{fig8}Saddle-node bifurcation structure for different
coupling parameters} $\lambda$. The static solution space is shown
for $\lambda=10,200$, and $1000$, with all other parameters as in
Fig. \ref{fig1}. The superscript on each solution labels its mass,
and the subscript labels the corresponding $\lambda$. For the values
considered here, the critical mass and the mass interval occupied
by the hairy solutions increase with $\lambda$. }
}{\footnotesize\par}
\end{figure}

\begin{figure}[h]
\begin{centering}
\includegraphics[width=0.96\linewidth]{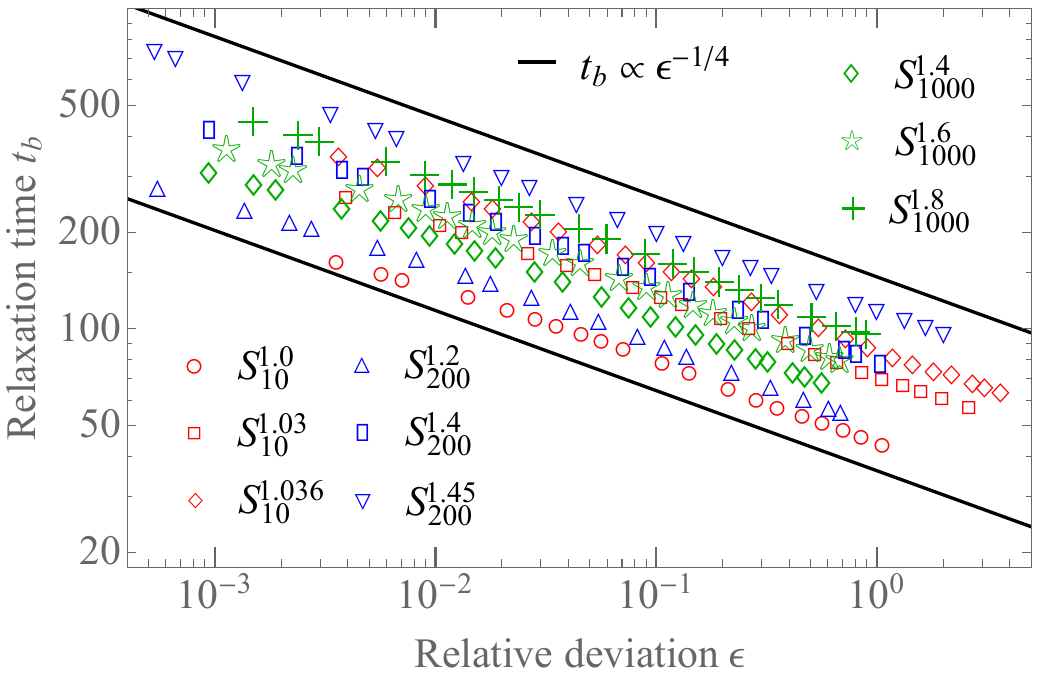}
\par\end{centering}
{\footnotesize\caption{{\footnotesize\label{fig9}Bottleneck time} $t_{b}${\footnotesize{}
as a function of the relative amplitude deviation} $\epsilon${\footnotesize{}
for three initial masses at each of }$\lambda=10,200$, and $1000${\footnotesize .
The solid black lines have slope} $-1/4${\footnotesize . The fitted
exponents for the nine families are listed in Table} \ref{tab:scaling-exponents}{\footnotesize . }}
}{\footnotesize\par}
\end{figure}

Varying $\lambda$ changes the equilibrium diagram itself. The critical
mass and the mass interval occupied by hairy solutions both increase
across the examples in Fig. \ref{fig8}. We select three initial masses
for each of $\lambda=10,200$, and $1000$ and fit the nine series
in Fig. \ref{fig9} independently to $t_{b}=C_{b}\epsilon^{-\nu}$
in logarithmic space, with both $C_{b}$ and $\nu$ free. 

The fits over the full range in Table \ref{tab:scaling-exponents}
yield $0.2332\leq\nu\leq0.2511$. These effective exponents cluster
near $1/4$, although several deviations exceed the quoted fit standard
errors. The fits include points away from threshold and do not by
themselves determine the limiting exponent. 

\begin{table}[t]
\caption{
Critical amplitudes $p_*$ and effective exponents $\nu$ for the nine families in Fig. \ref{fig9}.
The quoted uncertainties are the standard errors of the logarithmic fits at fixed \(t_0\).
}
\label{tab:scaling-exponents}
\renewcommand{\arraystretch}{1.35}
\begin{ruledtabular}
\begin{tabular}{ccc}
Initial solution & $p_*$ & Fitted exponent $\nu$ \\
\hline
\makebox[3em][l]{$S_{10}^{1.0}$}    & 0.014057 & $0.2370\pm0.0034$ \\
\makebox[3em][l]{$S_{10}^{1.03}$}   & 0.007618 & $0.2376\pm0.0022$ \\
\makebox[3em][l]{$S_{10}^{1.036}$}  & 0.005500 & $0.2511\pm0.0014$ \\
\makebox[3em][l]{$S_{200}^{1.2}$}   & 0.036414 & $0.2332\pm0.0039$ \\
\makebox[3em][l]{$S_{200}^{1.4}$}   & 0.021026 & $0.2443\pm0.0021$ \\
\makebox[3em][l]{$S_{200}^{1.45}$}  & 0.014948 & $0.2485\pm0.0007$ \\
\makebox[3em][l]{$S_{1000}^{1.4}$}  & 0.052977 & $0.2442\pm0.0035$ \\
\makebox[3em][l]{$S_{1000}^{1.6}$}  & 0.044141 & $0.2411\pm0.0026$ \\
\makebox[3em][l]{$S_{1000}^{1.8}$}  & 0.033239 & $0.2455\pm0.0021$ \\
\end{tabular}
\end{ruledtabular}
\end{table}

The initial black hole and the pulse profile affect the threshold
amplitude $p_{*}$. Changing $\lambda$ also modifies the critical
background and the coefficients of the effective equation. We now
examine why these changes can preserve the same leading scaling behavior. 

\subsection{Effective Dynamics Near the Saddle-Node Bifurcation}

\subsubsection{Effective potential and scaling argument}

At the fold, the stable and unstable scalarized solutions share a
zero-frequency mode. To describe the slow motion along this direction,
we use the inertial saddle-node model of Ref. \citep{zhang2026black}
and examine how an independent trigger enters it \citep{kuznetsov1998elements,carr2012applications,keener2019principles}.
We denote the mass detuning from the static fold by $\varepsilon=(M-M_{*})/M_{*}$.
For $\varepsilon>0$, the formal reduction in Sec.IV.B.2, subject
to the matching assumption in equation (\ref{eq:69}), gives 
\begin{equation}
\frac{d^{2}\Lambda}{dt^{2}}=-\mu\varepsilon-\beta\Lambda^{2},\ \ \mu,\beta>0,\label{eq:d2}
\end{equation}
where $\Lambda=\varepsilon^{1/2}A$ is the physical amplitude. This
equation describes a unit-mass particle moving in a weakly tilted
cubic potential 
\begin{equation}
V(\Lambda)=\mu\varepsilon\Lambda+\frac{\beta}{3}\Lambda^{3}.\label{eq:40}
\end{equation}
The local structure of the potential changes as the mass crosses the
fold. Formally extending equation (\ref{eq:40}) to $\varepsilon<0$,
we obtain two stationary points, $\Lambda_{\pm}=\pm\sqrt{-\mu\varepsilon/\beta}.$
Since $V^{\prime\prime}(\Lambda)=2\beta\Lambda$, the positive and
negative roots are a local minimum and a local maximum, respectively.
They represent the stable and unstable hairy branches at the level
of the local effective potential. At $\varepsilon=0$, the two stationary
points merge at $\Lambda=0$, where both $V^{\prime}$ and $V^{\prime\prime}$
vanish. This degeneracy reflects the appearance of the zero mode at
the bifurcation. 

For $\varepsilon>0$, no stationary point remains. The force is nevertheless
small near $\Lambda=0$, allowing the evolution to spend a prolonged
interval in the ghost region. Once the trajectory leaves this region,
the local approximation breaks down and the full evolution eventually
enters the QNM ringdown. 

The characteristic scales follow from the balance of the three terms
in equation (\ref{eq:d2}). In the slow region, the mass detuning
and the quadratic force are comparable, giving $\Lambda\sim\varepsilon^{1/2}$.
Balancing these terms against inertia then gives $\Lambda/t^{2}_{b}\sim\varepsilon$,
$t_{b}\sim\varepsilon^{-1/4}$. The exponent depends on the inertial
character of the reduced dynamics. A different trigger may change
the relation between the pulse amplitude and the mass detuning without
changing this balance. Similar inertial scaling occurs in elastic
snap-through instabilities \citep{gomez2017critical}. For comparison,
the first-order saddle-node equation gives a passage time proportional
to the inverse square root of the detuning \citep{kuehn2009scaling,gomez2019dynamics}. 

\subsubsection{Asymptotic reduction}

We start from the coupled scalar-field equations to identify how an
independent pulse in $\psi$ enters the effective dynamics of the
critical mode. In PG coordinates, the scalar evolution equations take
the form 
\begin{gather}
\partial^{2}_{t}\phi=\ensuremath{\mathcal{C}}\partial_{t}\phi+2\alpha\zeta\partial_{t}\partial_{r}\phi-\alpha^{2}(\zeta^{2}-1)\partial^{2}_{r}\phi\nonumber \\
-\frac{\alpha^{2}}{r}\left(\zeta^{2}-2+\frac{Q^{2}}{r^{2}f(\phi)}\right)\partial_{r}\phi+\frac{Q^{2}\alpha^{2}}{2r^{4}f^{2}(\phi)}\frac{df(\phi)}{d\phi},
\end{gather}
\begin{gather}
\partial^{2}_{t}\psi=\ensuremath{\mathcal{C}}\partial_{t}\psi+2\alpha\zeta\partial_{t}\partial_{r}\psi-\alpha^{2}(\zeta^{2}-1)\partial^{2}_{r}\psi\nonumber \\
-\frac{\alpha^{2}}{r}\left(\zeta^{2}-2+\frac{Q^{2}}{r^{2}f(\phi)}\right)\partial_{r}\psi,
\end{gather}
where
\begin{gather}
\ensuremath{\mathcal{C}}=\frac{\partial_{t}\alpha}{\alpha}+\frac{3\alpha\zeta}{2r}+\frac{r}{2\alpha\zeta}\left((\partial_{t}\phi)^{2}+(\partial_{t}\psi)^{2}\right)\nonumber \\
-\frac{r\alpha(\zeta^{2}-1)}{2\zeta}\left((\partial_{r}\phi)^{2}+(\partial_{r}\psi)^{2}\right)+\frac{Q^{2}\alpha}{2r^{3}\zeta f(\phi)}.
\end{gather}
The stress tensor of $\psi$ is quadratic in its derivatives. Since
$\psi_{*}=0$, a perturbation of $\psi$ does not source the metric
at linear order on the static background. Moreover, a static linear
perturbation $\delta\psi$ obeys equation (\ref{eq:dr}) on the critical
background. The same boundary conditions exclude a nontrivial regular,
decaying static mode in this sector. A finite pulse can nevertheless
change the mass through its stress tensor. Motivated by the separation
of time scales in Fig. \ref{fig6}, we model the evolution after the
initial transient by retaining this mass perturbation and neglecting
any independent slow response of $\psi$. We thus expand $\Psi=(\phi,\zeta,\alpha)$
about the critical solution. 

At the bifurcation point, the linearized field equations admit a zero
mode tangent to the two merging hairy branches. On the supercritical
side ($\varepsilon>0$), we introduce the slow time $T=\varepsilon^{1/4}t$
and expand the fields around the critical solution $\Psi_{*}=(\phi_{*},\zeta_{*},\alpha_{*})$:
\begin{gather}
\Psi(t,r)=\Psi_{*}(r)+\varepsilon^{1/2}A(T)\Psi_{0}(r)+\varepsilon^{3/4}\frac{dA(T)}{dT}\Psi_{l}(r)\nonumber \\
+\varepsilon\Psi_{n}(T,r)+\cdots.\label{eq:Psi}
\end{gather}
Here $\Psi_{0}=(\phi_{0},\zeta_{0},\alpha_{0})$ is the zero mode,
$\Psi_{l}=(\phi_{l},\zeta_{l},\alpha_{l})$ is the forced linear response,
and $\Psi_{n}=(\phi_{n},\zeta_{n},\alpha_{n})$ is the nonlinear response.
Near a saddle node, the displacement from the critical branch scales
as $\varepsilon^{1/2}$. 

At order $\varepsilon^{0}$, substitution reproduces the static equations
(\ref{eq:s1}-\ref{eq:s3}). At order $\varepsilon^{1/2}$, the equations
are homogeneous in the zero mode. The metric perturbations are determined
by the scalar zero mode through 
\begin{equation}
\zeta_{0}=-\frac{r(\zeta^{2}_{*}-1)\phi^{\prime}_{*}}{\zeta_{*}}\phi_{0},\ \ \alpha^{\prime}_{0}=r\phi^{\prime}_{*}(\alpha_{0}\phi^{\prime}_{*}+2\alpha_{*}\phi^{\prime}_{0}).
\end{equation}
With $\chi_{0}=r\phi_{0}$ and $dr_{*}=dr/\left[\alpha_{*}(1-\zeta^{2}_{*})\right]$,
the independent scalar equation becomes 
\begin{equation}
\frac{d^{2}\chi_{0}}{dr^{2}_{*}}+U(r_{*})\chi_{0}=0.\label{eq:dx}
\end{equation}
Here the effective potential $U(r_{*})$ is determined by the background
solution \citep{zhang2026black}. Because $\psi_{\ast}=0$, the additional
scalar field does not modify this operator. The physical zero mode
is regular at the horizon. At spatial infinity, the two homogeneous
behaviors are 
\begin{equation}
\phi^{(dec)}_{0}=\frac{q_{0}}{r}(1+\frac{M_{*}}{r}+\cdots),\ \ \phi^{(const)}_{0}=q_{1}(1-\frac{Q^{2}_{s*}}{r^{2}}+\cdots).
\end{equation}
The nondecaying constant mode is excluded by setting $q_{1}=0$. We
normalize the zero mode by setting $q_{0}=1$, but retain $q_{0}$
explicitly in the derivation below. 

\vspace{1.25ex}\noindent{\normalsize\itshape\bfseries\color{black} Forced linear response}

\vspace{0.5ex}\noindent{}At order $\varepsilon^{3/4}$, the term
proportional to $dA/dT$ produces a forced linear response rather
than a second soft mode. The metric constraints give 
\begin{equation}
\zeta_{l}=-\frac{r(\zeta^{2}_{*}-1)\phi^{\prime}_{*}}{\zeta_{*}}\phi_{l},\ \ \alpha^{\prime}_{l}=\frac{r\phi^{\prime}_{*}}{\zeta_{*}}[-\phi_{0}+\zeta_{*}\alpha_{l}\phi^{\prime}_{*}+2\zeta_{*}\alpha_{*}\phi^{\prime}_{l}].
\end{equation}
Eliminating the metric perturbations yields 
\begin{equation}
\frac{d^{2}\chi_{l}}{dr^{2}_{*}}+U(r_{*})\chi_{l}+S_{l}(r_{*})=0,\ \ \chi_{l}=r\phi_{l},\label{eq:dxl}
\end{equation}
with 
\begin{equation}
S_{l}(r_{*})=2\zeta_{*}\frac{d\chi_{0}}{dr_{*}}+\frac{d\zeta_{*}}{dr_{*}}\chi_{0}.
\end{equation}
Combining equations (\ref{eq:dx}) and (\ref{eq:dxl}) gives 
\begin{equation}
\frac{d}{dr_{*}}\left[\chi_{0}\frac{d\chi_{l}}{dr_{*}}-\chi_{l}\frac{d\chi_{0}}{dr_{*}}+\zeta_{*}\chi^{2}_{0}\right]=0.
\end{equation}
Equivalently, in the radial coordinate, 
\begin{equation}
\frac{d}{dr}\left[\zeta_{*}r^{2}\phi^{2}_{0}+\alpha_{*}r^{2}(1-\zeta^{2}_{*})(\phi_{0}\phi^{\prime}_{l}-\phi_{l}\phi^{\prime}_{0})\right]=0.\label{eq:52}
\end{equation}
This first integral relates the horizon-regular solution to its asymptotic
coefficients. The large-radius expansion of the forced response is
\begin{gather}
\phi_{l}(r)=q_{lc}(1-\frac{Q^{2}_{s*}}{r^{2}}+\cdots)-\frac{2q_{0}\sqrt{2M_{*}}}{\sqrt{r}}+\frac{q_{l0}}{r}\nonumber \\
+\frac{q_{0}(4M^{2}_{*}-Q^{2}-Q^{2}_{s*})}{\sqrt{2M_{*}}r^{3/2}}+O(r^{-2}).\label{eq:pil}
\end{gather}
The coefficient $q_{l0}$ multiplies the homogeneous zero-mode contribution
and is removed by defining $A(T)$ as the coefficient of the normalized
zero mode. Thus $q_{l0}=0$. The first integral determines the remaining
coefficient $q_{lc}$. At the horizon, regularity and $\zeta_{*}(r_{h})=1$
eliminate the Wronskian contribution. Evaluating the same first integral
at infinity gives 
\begin{equation}
q_{0}q_{lc}=r^{2}_{h}\phi_{0}(r_{h})^{2}.\label{eq:qq}
\end{equation}
Equation (\ref{eq:qq}) fixes $q_{lc}$ in terms of the horizon value
of the zero mode. For the regular solution considered here, setting
$q_{lc}=0$ would require $\phi_{0}(r_{h})=0$. We therefore retain
this constant contribution to the forced response, which was absent
from the expansion used in Ref. \citep{zhang2026black}. It is distinct
from the homogeneous constant mode excluded by $q_{1}=0$. Equation
(\ref{eq:pil}) describes the inner expansion, while the decay condition
at infinity applies to the full matched solution. 

\vspace{1.25ex}\noindent{\normalsize\itshape\bfseries\color{black} Nonlinear response and static mass perturbation}

\vspace{0.5ex}\noindent{}At order $\varepsilon$, both the inertial
term and quadratic self-interaction source the response. In addition,
the mass perturbation induced by the initial $\psi$-field pulse enters
through the time-independent integration function in the metric perturbation.
We write 
\begin{equation}
\zeta_{n}=\zeta^{(ind)}_{n}(T,r)+C_{\zeta}(r),
\end{equation}
where $\zeta^{(ind)}_{n}$ contains the scalar-induced linear and
quadratic contributions. The function $C_{\zeta}(r)$ describes the
portion of the nonlinear metric response associated with the mass
detuning. Since $\Psi_{n}$ is multiplied by the overall factor $\varepsilon$
in (\ref{eq:Psi}), $C_{\zeta}$ is the coefficient per unit mass
detuning. The metric perturbation associated with the static scalar
response $\gamma$ is 
\begin{equation}
\zeta_{\gamma}=-\frac{r(\zeta^{2}_{*}-1)\phi^{\prime}_{*}}{\zeta_{*}}\gamma+C_{\zeta}(r).
\end{equation}
The function $C_{\zeta}$ is determined by the linearized Hamiltonian
constraint, $\partial_{r}(2r\zeta_{*}C_{\zeta})+2r^{2}\zeta_{*}(\phi^{\prime}_{*})^{2}C_{\zeta}=0$.
Using the background equation $\alpha^{\prime}_{*}=r\alpha_{*}(\phi^{\prime}_{*})^{2}$,
we obtain $r\alpha_{*}\zeta_{*}C_{\zeta}=K$, where $K$ is an integration
constant. Normalizing the static mass perturbation according to $M=M_{*}(1+\varepsilon)$
fixes $K=M_{*}$, yielding 
\begin{equation}
C_{\zeta}(r)=\frac{M_{*}}{r\alpha_{*}(r)\zeta_{*}(r)}.
\end{equation}
It is regular at the horizon because $\alpha_{h}>0$ and $\zeta_{*}(r_{h})=1$.
At infinity, 
\begin{equation}
C_{\zeta}(r)\sim\frac{M_{*}}{\sqrt{2M_{*}}\sqrt{r}},
\end{equation}
which corresponds to an $O(\varepsilon)$ mass perturbation about
the critical background, since the actual metric shift is $\varepsilon C_{\zeta}$.
Substituting this contribution into the scalar equation produces an
additional static source 
\begin{equation}
Z(r_{*})=-2r\alpha^{2}_{*}(1-\zeta^{2}_{*})\zeta_{*}C_{\zeta}(\phi^{\prime\prime}_{*}+\frac{\phi^{\prime}_{*}}{r}).
\end{equation}
Using the explicit solution for $C_{\zeta}$, this becomes 
\begin{equation}
Z(r_{*})=-2M_{*}\alpha_{*}(1-\zeta^{2}_{*})(\phi^{\prime\prime}_{*}+\frac{\phi^{\prime}_{*}}{r}).
\end{equation}
Its projection onto the zero mode is 
\begin{equation}
\mathcal{M}_{Z}\equiv\int^{+\infty}_{-\infty}\chi_{0}Zdr_{*}=-2M_{*}\int^{+\infty}_{r_{h}}\phi_{0}(r)\frac{d}{dr}[r\phi^{\prime}_{*}(r)]dr.
\end{equation}
In Ref. \citep{zhang2026black}, the mass shift was inferred from
the asymptotic behavior of the static scalar response. Here we retain
the integration term $C_{\zeta}$ in the radial constraint. This term
carries the prescribed mass perturbation and generates the source
$Z$ in the scalar equation. Its projection $\mathcal{M}_{Z}$ determines
the driving term in the reduced equation. The scalar equation at order
$\varepsilon$ then takes the form 
\begin{equation}
\frac{d^{2}\chi_{n}}{dr^{2}_{*}}+U(r_{*})\chi_{n}+S_{n}(r_{*},T)=0,\ \ \chi_{n}=r\phi_{n},\label{eq:dxn}
\end{equation}
with 
\begin{equation}
S_{n}(r_{*},T)=X(r_{*})\frac{d^{2}A}{dT^{2}}+Y(r_{*})A^{2}+Z(r_{*}).\label{eq:dSn}
\end{equation}
The inertial source receives contributions from the zero mode and
the forced linear response, 
\begin{equation}
X=-(1-\zeta^{2}_{*})\chi_{0}+2\zeta_{*}\frac{d\chi_{l}}{dr_{*}}+\frac{d\zeta_{*}}{dr_{*}}\chi_{l}.
\end{equation}
The quadratic source $Y$ depends on the critical background and the
zero mode. Both coefficients are generically nonzero and must be retained.
Because $\psi_{\ast}=0$, the functionals $\ensuremath{U},\ensuremath{S_{l}},\ensuremath{X}$
and $Y$ reduce to the corresponding quantities of the single-field
EMS problem at the critical background. The additional source $Z$
accounts for the static mass perturbation. We separate the response
according to its physical origin: 
\begin{equation}
\phi_{n}(r,T)=\rho(r)\frac{d^{2}A}{dT^{2}}+h(r)A^{2}+\gamma(r).\label{eq:dpsin}
\end{equation}
The corresponding radial equations are 
\begin{equation}
\mathcal{L}_{0}(r\rho)=-X,\ \ \mathcal{L}_{0}(rh)=-Y,\ \ \mathcal{L}_{0}(r\gamma)=-Z,
\end{equation}
where 
\begin{equation}
\mathcal{L}_{0}=\frac{d^{2}}{dr^{2}_{\ast}}+U(r_{\ast}).
\end{equation}
Here $\rho$ describes the inertial response, $h$ the quadratic self-interaction,
and $\gamma$ the forced static response associated with the mass
perturbation. Their large-radius behaviors are 
\begin{align}
\rho(r) & \sim q_{0}\left(\frac{r}{2}+4M_{\ast}\ln\frac{r}{r_{h}}\right)-2q_{lc}\sqrt{2M_{\ast}r}+c_{\rho}+o(1),\nonumber \\
h(r) & \sim c_{h}+o(1),\label{eq:phr}\\
\gamma(r) & \sim q_{m}+o(1).\nonumber 
\end{align}
The constants $c_{\rho},c_{h}$, and $q_{m}$ are related to the bulk
sources through the Green identities derived below. We assume that
the forced response at order $\varepsilon^{3/4}$ admits a consistent
matching to the outer solution. At order $\varepsilon$, we further
assume that no residual constant contribution remains after matching.
\begin{equation}
c_{\rho}\frac{d^{2}A}{dT^{2}}+c_{h}A^{2}+q_{m}=0.\label{eq:69}
\end{equation}
A complete derivation would require an outer solution that consistently
matches both the forced response at order $\varepsilon^{3/4}$ and
the nonlinear response at order $\varepsilon$. We leave this calculation
for future work. To determine $q_{m}$, we apply the Green identity
to $\mathcal{L}_{0}(r\gamma)=-Z$: 
\begin{equation}
\left[\chi_{0}\frac{d(r\gamma)}{dr_{\ast}}-r\gamma\frac{d\chi_{0}}{dr_{\ast}}\right]^{+\infty}_{-\infty}=-\mathcal{M}_{Z}.
\end{equation}
The horizon contribution vanishes by regularity, while the asymptotic
contribution is $q_{0}q_{m}$. Hence 
\begin{equation}
q_{0}q_{m}=-\mathcal{M}_{Z}.\label{eq:dqm}
\end{equation}
Thus $q_{m}$ is fixed by the bulk projection $\mathcal{M}_{Z}$.
After the transient in $\psi$ has subsided, the effective description
retains the influence of the pulse through the mass perturbation,
which sources the critical mode through the metric constraints. 

\vspace{1.25ex}\noindent{\normalsize\itshape\bfseries\color{black} Wronskian projection and finite amplitude equation}

\vspace{0.5ex}\noindent{}The differential expression $\mathcal{L}_{0}$
is formally self-adjoint with respect to the measure $dr_{\ast}$.
Since the zero-mode solution $\chi_{0}$ approaches a nonzero constant
at spatial infinity, we perform the projection at a finite radius
$R$ and explicitly retain the boundary Wronskian. Multiplying equation
(\ref{eq:dxn}) by $\chi_{0}$ and using equation (\ref{eq:dx}),
we obtain the Green identity 
\begin{equation}
\left[\chi_{0}\frac{d\chi_{n}}{dr_{\ast}}-\chi_{n}\frac{d\chi_{0}}{dr_{\ast}}\right]^{r_{\ast}(R)}_{-\infty}=-\int^{r_{\ast}(R)}_{-\infty}\chi_{0}S_{n}dr_{\ast}.\label{eq:dzj}
\end{equation}
The horizon contribution vanishes for regular solutions, while the
outer boundary Wronskian must be retained. We define the bulk coefficients
\begin{equation}
a(R)=\int^{r_{\ast}(R)}_{-\infty}\chi_{0}Xdr_{\ast},\ \ b=\int^{+\infty}_{-\infty}\chi_{0}Ydr_{\ast}.
\end{equation}
Together with $\mathcal{M}_{Z}=\int^{+\infty}_{-\infty}\chi_{0}Zdr_{\ast}$,
the projected equation can be expressed as 
\begin{equation}
0=a(R)\frac{d^{2}A}{dT^{2}}+bA^{2}+\mathcal{M}_{Z}+\omega(R)+o(1),\ R\rightarrow\infty,\label{eq:dzf}
\end{equation}
where $\omega(R)$ denotes the total outer boundary Wronskian, including
the contributions from all three responses. The inertial contribution
requires particular care. From equation (\ref{eq:phr}), $\chi_{\rho}=r\rho=\frac{q_{0}}{2}r^{2}+4q_{0}M_{\ast}r\ln\frac{r}{r_{h}}-2q_{lc}\sqrt{2M_{\ast}}r^{3/2}+c_{\rho}r+o(r).$
Using $dr/dr_{\ast}=\alpha_{\ast}(1-\zeta^{2}_{\ast})=1-2M_{\ast}/r+\cdots$,
the inertial boundary Wronskian, with the orientation adopted in equation
(\ref{eq:dzf}), becomes 
\begin{equation}
\begin{aligned}\omega_{\mathrm{in}}(R)=\Bigg\{ & q^{2}_{0}\left[R+4M_{\ast}\ln\frac{R}{r_{h}}+\frac{7}{2}M_{\ast}\right]\\
 & -3q_{0}q_{lc}\sqrt{2M_{\ast}R}+q_{0}c_{\rho}\Bigg\}\frac{d^{2}A}{dT^{2}}+o(1).
\end{aligned}
\end{equation}
In particular, the finite contribution $q_{0}c_{\rho}\frac{d^{2}A}{dT^{2}}$
must be retained. The bulk coefficient has the asymptotic behavior
\begin{equation}
\begin{aligned}a(R)= & -q^{2}_{0}\left[R-r_{h}+4M_{\ast}\ln\frac{R}{r_{h}}\right]\\
 & +3q_{0}q_{lc}\sqrt{2M_{\ast}R}+a_{0}+o(1).
\end{aligned}
\end{equation}
We therefore define the regularized coefficient 
\begin{equation}
\begin{aligned}a_{0}=\lim_{R\to\infty}\Bigg\{ & a(R)+q^{2}_{0}\left[R-r_{h}+4M_{\ast}\ln\frac{R}{r_{h}}\right]\\
 & -3q_{0}q_{lc}\sqrt{2M_{\ast}R}\Bigg\}.
\end{aligned}
\end{equation}
The finite part of the inertial boundary Wronskian and the regularized
bulk coefficient give 
\begin{equation}
q_{0}c_{\rho}=-\left[a_{0}+q^{2}_{0}\left(\frac{7}{2}M_{\ast}+r_{h}\right)\right].\label{eq:78}
\end{equation}
Similarly, applying the Green identity to the quadratic and static
responses yields 
\begin{equation}
q_{0}c_{h}=-b,\ \ \ q_{0}q_{m}=-\mathcal{M}_{Z}.\label{eq:79}
\end{equation}
The terms proportional to $\sqrt{R}$, $R$, and $\ln R$ cancel between
the boundary Wronskian and the bulk integral. In particular, the $\sqrt{R}$
terms arise from the nonzero coefficient $q_{lc}$. The resulting
Green identities relate the finite response coefficients to the bulk
integrals. Combining equations (\ref{eq:78}) and (\ref{eq:79}) with
the matching assumption (\ref{eq:69}), and defining $D\equiv a_{0}+q^{2}_{0}\left(\frac{7}{2}M_{\ast}+r_{h}\right)$,
we obtain 
\begin{equation}
0=D\frac{d^{2}A}{dT^{2}}+bA^{2}+\mathcal{M}_{Z},\label{eq:dzff}
\end{equation}
Finally, introducing the physical amplitude $\Lambda=\varepsilon^{1/2}A$
and restoring $t=\varepsilon^{-1/4}T$, we recover the inertial equation
(\ref{eq:d2}), 
\begin{equation}
\frac{d^{2}\Lambda}{dt^{2}}=-\mu\varepsilon-\beta\Lambda^{2},\label{eq:d22}
\end{equation}
 where \begin{equation}
\begin{aligned}
D &= a_0 + q_0^2\left(\frac{7}{2}{M}_* + r_h\right), \\
\mu &= \frac{\mathcal{M}_Z}{D} = -\frac{q_0 q_m}{D} \\
&= -\frac{2M_*}{D} \int_{r_h}^{\infty} \phi_0(r)\frac{d}{dr} [r\phi_*'(r)]\,dr, \\
\beta &= \frac{b}{D}.
\end{aligned}
\end{equation}The matching coefficient $q_{lc}$ contributes to the finite inertial
coefficient $D$ through $a_{0}$, while $\mathcal{M}_{Z}$ determines
the mass-induced driving term. For the branch orientation considered
here, we take $\mu,\beta>0$, consistent with the disappearance of
the two nearby equilibria for $\varepsilon>0$. Equation (\ref{eq:d22})
therefore describes an inertial saddle-node normal form, in which
the mass excess provides a constant driving term and the quadratic
nonlinearity controls the slow passage through the ghost region. The
resulting amplitude and timescale satisfy 
\begin{equation}
\Lambda\sim\varepsilon^{1/2},\ \ t_{b}\sim\varepsilon^{-1/4}.
\end{equation}
The numerical mass deviation $\varepsilon_{{\rm num}}=(M_{p}-M_{p_{*}})/M_{p_{*}}$
is defined relative to the total initial mass at the dynamical threshold,
whereas $\varepsilon$ in equation (\ref{eq:d22}) measures the mass
detuning from the static fold. The two quantities lead to the same
asymptotic exponent if they are proportional to leading order near
threshold. The proportionality factor can depend on the initial data
and on the fraction of the injected energy that remains near the black
hole. 

\subsubsection{Data collapse}

\begin{figure*}[t]
\centering
\includegraphics[width=\textwidth]{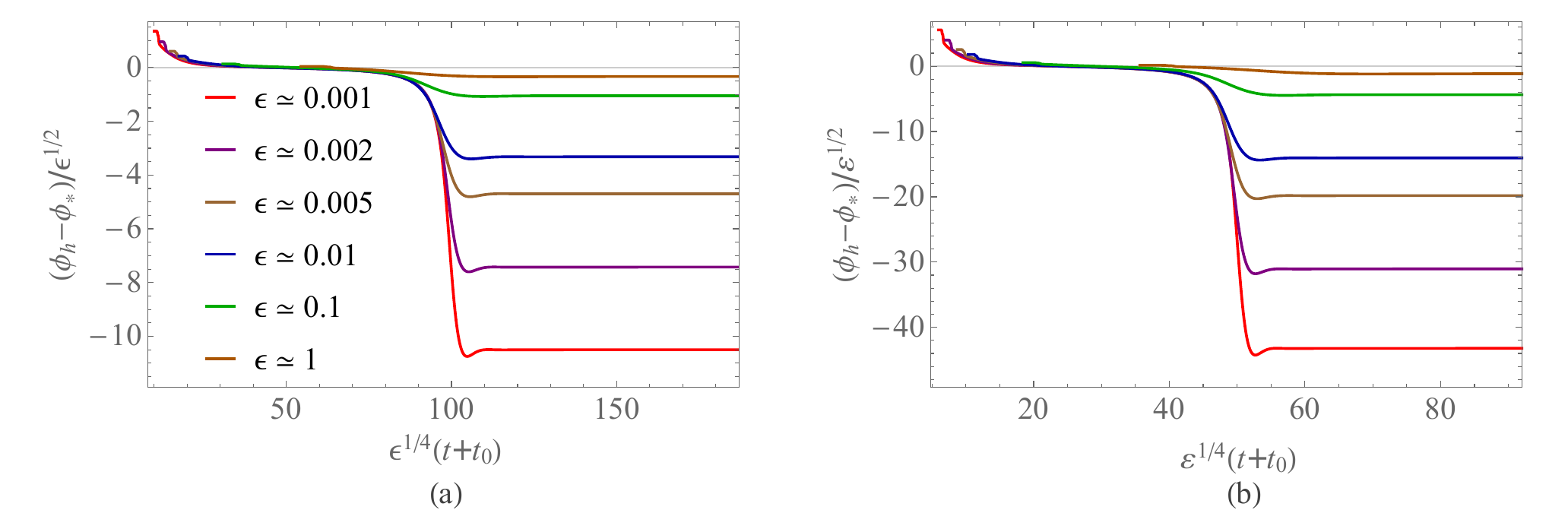}
\caption{Rescaled horizon trajectories for Gaussian pulses. The same evolutions are shown using (a) the relative pulse amplitude deviation and (b) the initial mass deviation. The time and amplitude are rescaled according to equation \eqref{eq:83}.}
\label{fig10}
\end{figure*}

The reduced equation predicts the characteristic time and amplitude
scales of the slow evolution. After rescaling, the leading equation
is independent of the mass detuning. A common trajectory further requires
comparable rescaled amplitudes and velocities upon entering the slow
regime. For a given family of initial data, we therefore test the
scaling form 
\begin{equation}
\phi_{h}(t;\delta)-\phi_{*}\simeq\delta^{1/2}\mathcal{F}\left[\delta^{1/4}(t+t_{0})\right].\label{eq:83}
\end{equation}
Here $\phi_{*}\simeq0.33471$ is the horizon value of the scalar field
at the bifurcation, and $\delta$ measures the distance from the dynamical
threshold. We test equation (\ref{eq:83}) using Gaussian pulses by
plotting $(\phi_{h}-\phi_{*})/\delta^{1/2}$ against $\delta^{1/4}(t+t_{0})$.
We use $\delta=\epsilon$ in Fig. \ref{fig10}$(a)$ and $\delta=\varepsilon_{{\rm num}}$
in Fig. \ref{fig10}$(b)$. 

The rescaled trajectories overlap most clearly during the slow stage
and separate as the black hole leaves the vicinity of the fold. The
overlap supports the simultaneous scaling of time and amplitude predicted
by the reduced equation. It provides an additional test of the effective
dynamics beyond the lifetime scaling alone. 

\subsection{Comparison with Type I Critical Behavior}

To distinguish the nonlinear bottleneck from Type I critical behavior,
we now consider evolutions in the invariant sector $\psi=P=0$. We
perturb the original scalar field $\phi$ and tune the pulse amplitude
toward the threshold separating hairy and bald final states. The intermediate
configuration is then an unstable scalarized black hole on the branch
that terminates at the saddle-node point. 

Near a critical solution with a single growing mode, the scalar field
takes the form 
\begin{equation}
\phi_{p}(t,r)\approx\phi_{C}(r)+(p-p_{*})e^{\eta_{\phi}t}\delta\phi_{u}(r)+stable\ modes.\label{eq:phi}
\end{equation}
Here $\phi_{C}(r)$ is the scalar profile of the unstable solution
$C_{0}$ or $C_{2}$, and $\delta\phi_{u}(r)$ is its unstable mode
with growth rate $\eta_{\phi}>0$ \citep{zhang2022critical,Jiang2024}.
For a generic family of initial data crossing the critical surface,
the initial amplitude of this mode is proportional to $p-p_{*}$.
The evolution leaves the vicinity of the critical solution when the
growing perturbation reaches a fixed magnitude. It follows that 
\begin{equation}
\tau\simeq-\gamma\ln|p-p_{*}|+C,\ \ \gamma=\eta^{-1}_{\phi}.\label{eq:85}
\end{equation}
For a given critical solution, tuning $p$ toward $p_{*}$ reduces
the initial amplitude of the unstable mode while leaving its growth
rate unchanged. A similar relation between the lifetime and the growth
rate of a single unstable mode was found for colored black holes in
Einstein-Yang-Mills theory \citep{choptuik1999new,bizon2000remark}. 

\begin{figure}[h]
\begin{centering}
\includegraphics[width=0.96\linewidth]{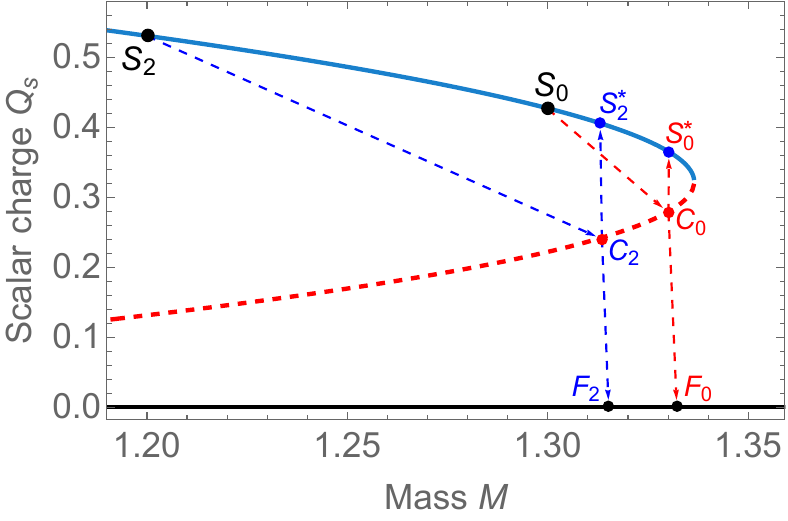}
\par\end{centering}
{\footnotesize\caption{{\footnotesize\label{fig11}Schematic trajectories for Type I critical
evolution in the static solution space. The stable hairy, unstable
hairy, and bald branches are shown in solid blue, dashed red, and
solid black, respectively. Each family starts from $S_{i}$, approaches
the unstable solution $C_{i}$, and eventually settles to either $S^{*}_{i}$
or $F_{i}$. The red and blue arrows correspond to $i=0$ and $i=2$,
respectively. }}
}{\footnotesize\par}
\end{figure}

We use a positive Gaussian pulse, $\delta\phi=pe^{-(r-16)^{2}/4}$,
to drive the system toward the unstable hairy branch. We set $\Pi_{{\rm in}}=\Pi_{s}+\partial_{r}\delta\phi$,
following the same prescription as in equation (\ref{eq:32}). Figure
\ref{fig11} illustrates the two families of evolutions considered
here. Starting from $S_{0}$ or $S_{2}$, the black hole approaches
the corresponding unstable solution $C_{0}$ or $C_{2}$. It subsequently
settles to a stable hairy solution $S^{*}_{0}$ or $S^{*}_{2}$, or
to a bald black hole $F_{0}$ or $F_{2}$. 

\begin{figure}[h]
\begin{centering}
\includegraphics[width=0.96\linewidth]{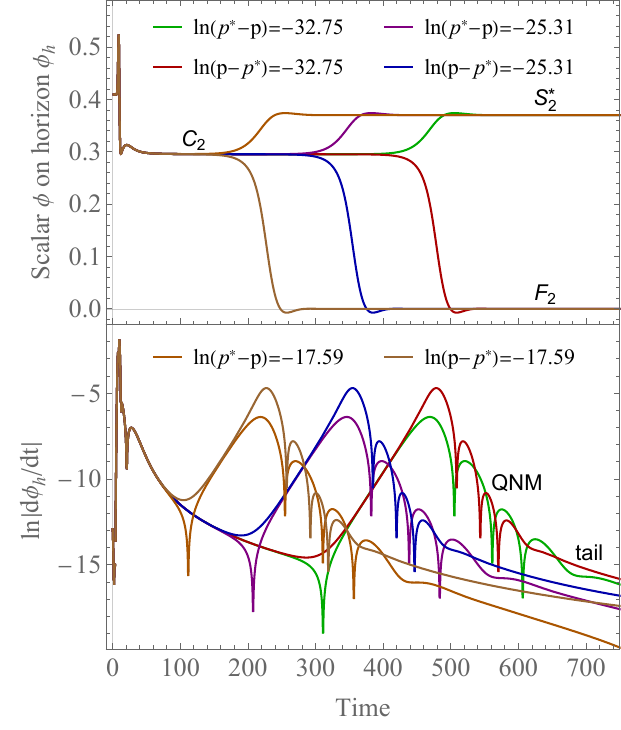}
\par\end{centering}
{\footnotesize\caption{{\footnotesize\label{fig12}Type I critical evolution from $S_{2}$.
The upper panel shows} $\phi_{h}(t)${\footnotesize , and the lower
panel shows} $\ln|d\phi_{h}/dt|${\footnotesize . Each pair of evolutions
approaches the unstable solution $C_{2}$ before separating toward
the stable hairy solution $S^{*}_{2}$ or the bald solution $F_{2}$.
The initial perturbation is $\delta\phi=pe^{-(r-16)^{2}/4}$, and
the threshold is $p_{*}\simeq0.02244078450063$. The logarithmic distances
are evaluated using the unrounded value of $p_{*}$. }}
}{\footnotesize\par}
\end{figure}

Figure \ref{fig12} shows the evolution from $S_{2}$ through the
vicinity of $C_{2}$. After the initial transient, $\phi_{h}$ develops
a plateau whose value agrees with that of the independently constructed
unstable solution $C_{2}$ and lies below the value at $B$. During
departure from the plateau, $\ln|d\phi_{h}/dt|$ grows approximately
linearly, as expected for an unstable mode with exponential growth. 

Evolutions on opposite sides of the threshold approach the same intermediate
configuration before separating toward $S^{*}_{2}$ and $F_{2}$.
The sign of the unstable mode amplitude determines the direction of
departure, while its magnitude determines how long the evolution remains
near $C_{2}$. 

\begin{figure}[h]
\begin{centering}
\includegraphics[width=0.96\linewidth]{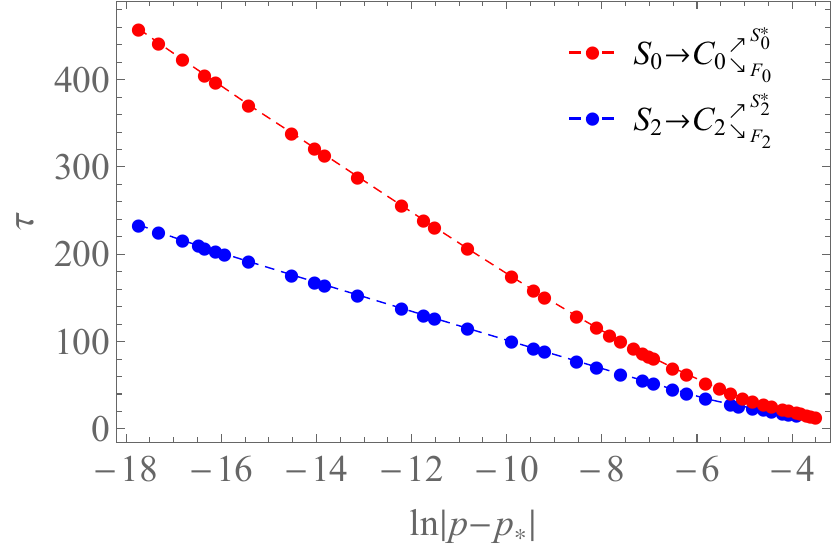}
\par\end{centering}
{\footnotesize\caption{{\footnotesize\label{fig13}Residence time $\tau$ as a function of
$\ln|p-p_{*}|$ for Type I critical evolution. Red and blue points
correspond to the families approaching $C_{0}$ and $C_{2}$, respectively.
Each family has its own threshold $p_{*}$. The approximately linear
trends are consistent with the logarithmic scaling in }equation (\ref{eq:85}){\footnotesize . }}
}{\footnotesize\par}
\end{figure}

Figure \ref{fig13} shows the residence time for the two families
starting from $S_{0}$ and $S_{2}$. We determine $p_{*}$ separately
for each family and measure $\tau$ from $t=0$ to the maximum of
$\ensuremath{|d\phi_{h}/dt|}$ following the plateau. For both families,
$\tau$ increases approximately linearly with $-\ln\left|p-p_{*}\right|$,
in agreement with equation (\ref{eq:85}). The slopes need not coincide
because the two families approach different unstable solutions, $C_{0}$
and $C_{2}$, whose growth rates can differ. 

\vspace{1.25ex}\noindent{\normalsize\itshape\bfseries\color{black} Physical origin of the two lifetime scalings}

\vspace{0.5ex}\noindent{}Figures \ref{fig2} and \ref{fig12} show
that a prolonged plateau in the horizon scalar field can arise through
two distinct mechanisms. In Type I evolution, the plateau corresponds
to an existing unstable equilibrium. The black hole remains close
to this solution until the growing mode becomes sufficiently large.
In the bottleneck regime, the nearby hairy equilibria have already
disappeared. The plateau instead reflects slow passage through the
region formerly occupied by these solutions. 

The role of the control parameter differs in the two cases. Near a
fixed Type I critical solution, tuning the pulse amplitude reduces
the initial projection onto the unstable mode. The finite growth rate
of this mode leads to the logarithmic lifetime in equation (\ref{eq:85}).
Beyond the fold, approaching the threshold reduces the effective mass
detuning and weakens the force driving the slow motion. The balance
between inertia, mass detuning, and the quadratic term then gives
the power law in equation (\ref{eq:37}). 

The effective potential in equation (\ref{eq:40}) provides a local
connection between the two mechanisms. Formally extending the inertial
model to $\varepsilon<0$, we linearize equation (\ref{eq:d2}) about
the unstable stationary point $\Lambda_{-}$. The corresponding growth
rate satisfies 
\begin{equation}
\eta^{2}_{{\rm eff}}=-V^{\prime\prime}(\Lambda_{-})=2\sqrt{-\mu\beta\varepsilon},\label{eq:86}
\end{equation}
and hence 
\begin{equation}
\eta_{{\rm eff}}=\sqrt{2}(-\mu\beta\varepsilon)^{1/4}.\label{eq:87}
\end{equation}
Within this local model, the growth rate vanishes as the two stationary
points merge. At the fold, the linear term disappears and the quadratic
force becomes the leading contribution along the critical direction.
Beyond the fold, the mass detuning provides an additional driving
term. 

This limit differs from the tuning performed in Fig. \ref{fig13}.
For a fixed family of initial data, $p\to p_{*}$ selects an unstable
black hole with a finite growth rate. By contrast, $\varepsilon\to0^{-}$
moves the unstable equilibrium itself toward the fold. Testing the
predicted dependence of the growth rate on the mass detuning would
require a calculation of the unstable spectrum along this branch. 

The perturbation channel affects which of these regimes is reached.
In the extended EMS system, the transformation $(\psi,P)\rightarrow(-\psi,-P)$
leaves the gravitational source unchanged. Pulses of equal magnitude
and opposite sign therefore produce identical evolutions of the metric
and the scalar hair. For a fixed nonzero background $\phi_{s}$, reversing
$\delta\phi$ alone is not a symmetry. In the configurations studied
here, a positive perturbation of $\phi$ can lead to Type I critical
behavior, while a negative perturbation can drive the black hole beyond
the fold \citep{zhang2026black}. 

The bottleneck can thus be accessed through either scalar field. The
perturbation influences which region of the equilibrium diagram is
reached, while the local dynamics determines the origin and scaling
of the subsequent delay. 

\section{Summary and Discussion}

We have investigated how nonlinear critical relaxation is triggered
in scalarized black holes and how it is related to the equilibrium
structure of the EMS theory. A pulse in an additional minimally coupled
scalar field can drive the black hole beyond the saddle-node bifurcation
without changing the underlying static branches. The resulting evolution
exhibits a prolonged bottleneck before the rapid loss of scalar hair. 

The decomposition of the outgoing energy flux separates the initial
perturbation from the delayed response of the hair. Radiation in the
perturbing field is concentrated at early times, while the main burst
in the original scalar field occurs progressively later as the threshold
is approached. The threshold depends on the initial black hole and
the pulse profile. Across the families studied, the bottleneck lifetime
exhibits an approximate scaling $t_{b}\propto\epsilon^{-1/4}$. 

Our asymptotic analysis identifies how the mass perturbation enters
the effective dynamics of the critical zero mode. Retaining the forced
linear response and the bulk source associated with the mass perturbation
leads, under the matching assumption in equation (\ref{eq:69}), to
an inertial saddle-node equation. The overlap of the rescaled horizon
trajectories during the slow stage supports the predicted scalings
of both time and amplitude. 

The same equilibrium structure also supports Type I critical behavior.
In this case, an unstable scalarized black hole provides the intermediate
state, and the growth of its unstable mode determines the logarithmic
lifetime. Beyond the fold, the nearby hairy equilibria have disappeared
and the leading nonlinear terms govern the slow passage. Our results
show how similar intermediate plateaus can arise from distinct dynamical
mechanisms within the same black hole solution space. 

An open question is how the dynamics changes as the unstable hairy
solution approaches the fold. The local effective potential suggests
that the instability weakens as the two branches merge. A calculation
of the unstable spectrum along this branch could test this prediction
and clarify the connection between the two critical regimes. Matching
the inner expansion to an explicit outer solution would further clarify
the range of validity of the reduced equation. 

\section*{Acknowledgments}

This work was supported by the National Natural Science Foundation
of China (NSFC) (Grant Nos. 12375048, 12361141825, and 12575047). 

\bibliographystyle{apsrev4-2ideal}
\bibliography{BHQhair}
 
\end{document}